\documentclass[5p]{elsarticle}
\usepackage{graphicx} 
\usepackage{natbib}
\usepackage{hyperref}
\usepackage{lineno}
\usepackage{subcaption}
\usepackage{siunitx}
\usepackage{svg}
\usepackage{tikz}

\usetikzlibrary{shapes.geometric, arrows, fit, positioning, calc}

\usepackage[prefix, nopostdot, nonumberlist]{glossaries-extra}
\usepackage{xspace}
\usepackage{mathrsfs}
\renewcommand{\glossarysection}[2][]{}
\newcommand{\mynewabbreviation}[4][]{%
  \newabbreviation[#1]{#2}{#3}{#4}%
  \expandafter\newcommand\csname #2\endcsname{\gls{#2}\xspace}%
  \expandafter\newcommand\csname #2s\endcsname{\glspl{#2}\xspace}%
  \expandafter\newcommand\csname a#2\endcsname{\pgls{#2}\xspace}%
  \expandafter\newcommand\csname an#2\endcsname{\pgls{#2}\xspace}%
}
\setabbreviationstyle[long]{long}
\glsdisablehyper
\GlsXtrEnableEntryCounting{abbreviation}{1}

\newcommand{\degree}{$^\circ$\xspace}
\newcommand{\dmax}{d_\text{max}}

\newcommand{\fluence}{\mathscr{F}}
\newcommand{\vxB}{{\vec v \times \vec B}}
\newcommand{\cel}{c_\text{el}}
\newcommand{\fGS}{f_\text{GS}}
\newcommand{\Eem}{E_\text{EM}}
\newcommand{\Egeo}{E_\text{geo}}
\newcommand{\arel}{a_\text{rel}}

\newcommand{\Offline}{\mbox{$\overline{\textrm{Off}}$\hspace{.05em}%
    \raisebox{.4ex}{$\underline{\textrm{line}}$}}\xspace}

\input{acronyms.acr}

\journal{Astroparticle Physics}

\begin{document}

\begin{frontmatter}

\title{Radio Reconstruction of Inclined Air Showers with Information Field Theory}

\author[KIT]{Simon Str\"ahnz}
\author[KIT,VUB]{Tim Huege}
\author[MPA,LMU]{Vincent Eberle}
\author[MPA,DZA,LMU,ORIGINS]{Torsten En\ss lin}
\author[MPA,KIPAC]{Philipp Frank}
\author[ECAP,DESY]{Anna Nelles}
\author[ECAP]{Karen Terveer}

\affiliation[KIT]{
    organization={Karlsruhe Institute of Technology (KIT)},
    addressline={Kaiserstra\ss e 12},
    postcode={76131},
    city={Karlsruhe},
    country={Germany}
}
\affiliation[VUB]{
    organization={Astrophysical Institute, Vrije Universiteit Brussel},
    addressline={Pleinlaan 2},
    postcode={1050},
    city={Brussel},
    country={Belgium}
}
\affiliation[MPA]{
    organization={Max-Planck-Institute for Astrophysics},
    addressline={Karl-Schwarzschild-Stra\ss e 1},
    postcode={85748},
    city={Garching b. M\"unchen},
    country={Germany}
}
\affiliation[LMU]{
    organization={Ludwig-Maximilians-Universit\"at M\"unchen},
    addressline={Geschwister-Scholl-Platz 1},
    postcode={80539},
    city={M\"unchen},
    country={Germany}
}
\affiliation[DZA]{
    organization={Deutsches Zentrum für Astrophysik},
    addressline={Postplatz 1},
    postcode={02826},
    city={G\"orlitz},
    country={Germany}
}
\affiliation[ORIGINS]{
    organization={Excellence Cluster ORIGINS},
    addressline={Boltzmannstr. 2},
    postcode={85748},
    city={Garching b. M\"unchen},
    country={Germany}
}
\affiliation[ECAP]{
    organization={Erlangen Centre for Astroparticle Physics, Friedrich-Alexander-Universit\"at Erlangen-N\"urnberg},
    addressline={Nikolaus-Fiebiger-Str. 2},
    postcode={91058},
    city={Erlangen},
    country={Germany}
}
\affiliation[DESY]{
    organization={Deutsches Elektronen-Synchrotron DESY},
    addressline={Platanenallee 6},
    postcode={15738},
    city={Zeuthen},
    country={Germany}
}
\affiliation[KIPAC]{
    organization={Kavli Institute for Particle Astrophysics \& Cosmology (KIPAC), Stanford University},
    addressline={452 Lomita Mall},
    postcode={94305},
    city={Stanford},
    state={CA},
    country={USA}
}

\begin{abstract}
We present a new method for reconstructing inclined extensive air showers from radio measurements based on Information Field Theory.
This Bayesian approach is based on a full forward model of air shower radio emission from the main observables (electromagnetic energy, distance to shower maximum, arrival direction) to the electric field.
As a semi-parametric model, it includes not only established models of the radio emission, but also accounts for deviations from these parametrisations using Gaussian processes.
Noise from narrowband emitters is also modelled explicitly, alleviating the necessity for filtering.
Application to CoREAS simulations, including measured noise and a realistic instrument response, has shown that this method reaches an energy resolution of 6\%, a resolution in the distance to the shower maximum of 8\%, and an angular resolution of $0.05^\circ$ in azimuth and zenith angle.
This remarkable angular resolution, while not unrealistic, should nevertheless be validated in the future by comparison with more established reconstruction methods.
For the first time, this method combines the reconstruction of the electric field, the electromagnetic energy and the arrival direction, with a performance that ranges from competitive to exceeding that of established methods.
\end{abstract}


\end{frontmatter}

\section{Introduction}
The detection of \eas with radio antennas has established itself as a viable and cost-effective method for observatories probing the highest energy particles \cite{HUEGE20161}.
Naturally, it also requires a step of air shower reconstruction, inferring the properties of the air shower, and thus also of the primary \CR particle, from the signals measured by the antennas on the ground.
In the past, many different methods have been implemented for such a reconstruction, although it is usually necessary to divide them into those methods applicable to vertical (up to $\simeq 60^\circ$ zenith angle) and those applicable to inclined showers (beyond $\simeq 60^\circ$ zenith angle).

A standard method for the reconstruction of inclined air showers can be found in the method employed for the \rd of the Pierre Auger Observatory~\cite{straehnz_icrc25_rd_reco}.
This provides a good example of the step-by-step process that is typical for these reconstructions:
First, the electric field is calculated from the measured voltage in the antennas.
This step includes filtering and unfolding of the directional antenna response and analogue chain.
In a second step, the arrival times of the radio pulses are fitted to a wavefront model to obtain the arrival direction of the air shower.
Finally, the lateral distribution of the signal strength is fitted to obtain the total energy radiated in the form of radio waves for a given frequency band, the so-called ``radiation energy''.
The established methods to infer the slant depth of the shower maximum, a mass-sensitive parameter, are very computationally extensive, requiring Monte Carlo simulations of a large number of air showers per measured shower\cite{Buitink:2014eqa, aera_xmax}.

These methods all encounter one central challenge in the calculation of the electric field radiated by the air shower: Measurement noise is hard to deal with.
While there are several approaches of filtering the narrowband \rfi (see for example the DTFT technique discussed in \cite{straehnz_icrc25_rd_reco}), this kind of filtering will necessarily remove some of the signal power that came from the air shower.
Additionally, the unfolding of the antenna response attempts to solve an ill-posed problem: The response equation relating the measured voltage to the inducing electric field can be expressed as a system of linear equations, which, however, has no guarantee to be invertible.
As the application of this inverse also has no method to deal with the inherent measurement noise, it is greatly amplified in those areas, where the instrument response has a low gain.
The result is a reconstructed electric field, that only approximately describes the radiated field and whose uncertainties are difficult to estimate.

Here, we present a new method for the reconstruction of inclined air showers, based on Bayesian Inference and \ift \citep{2009PhRvD..80j5005E,ensslinIFT}.
In this method, we explicitly take into account the instrument response, measurement noise, physics knowledge, and shower-to-shower  fluctuations in order to construct a forward model of the processes that lead to the observed data.
For that purpose we describe a probabilistic, fully differentiable, semi-parametric forward model that describes the voltage traces measured for inclined extensive air showers induced by ultra-high energy cosmic rays.
The model is based on established descriptions of the emission of air showers, including a model for the lateral signal distribution~\cite{schlueter_2023_signal_model} and the spectral shape of the electric field~\cite{martinelli2023parameterizationofthefrequencyspectrum}, which are then tied together to find the expected electric field pulse for any position on the ground.
Using the full instrument response function, the expected measured voltage for each antenna is calculated.
Adding small, non-parametrically modelled, deviations, this model is capable of describing any possible measurement while preserving the information about the main shower observables, which makes it very well suited for reconstruction.
Since the models used here are only applicable to inclined air showers, the following study will be focused on them.
For a very similar approach to reconstructing vertical air showers see Terveer et al.~\cite{TERVEER2026103241}.
\section{Information Field Theory}
\ift~\cite{2009PhRvD..80j5005E,ensslinIFT} provides a framework for Bayesian Inference and especially its applications to measurement processes in physics.
\ift algorithms to infer field and other signal quantities can be implemented using the
``NIFTy'' Python-package \cite{niftyre} for Numerical Information Field Theory.
With NIFTy a forward model of the signal generation and its measurement process can be implemented.
If exposed to real data, NIFTy can invert this model probabilistically using \vi algorithms that are designed to operate in very high dimensions.
At its core, NIFTy provides two \vi algorithms (\mgvi and \geovi~\cite{knollmueller2020metricgaussianvariationalinference,frank2021geometricvariationalinference}) and model building techniques with stochastic processes, but it is widely extensible to most common applications of Bayesian inference.
The successful application  of \ift has been demonstrated not only within astroparticle physics (see for example \cite{welling2021reconstructionnonrepeatingradiopulses, Straehnz_arena_24, TERVEER2026103241, Watanabe:2025lS}) but also in astrophysics with highlights in Galactic cartography, black hole imaging,  and gamma ray sky reconstruction \cite{2024A&A...685A..82E,arras2022m87,scheelplatz2023fermi}.
For this work, the \vi algorithms and stochastic processes will be combined with the in depth knowledge of the radio signals from \eass in a semi-parametric model.
This is easily possible using the ``NIFTy'' Python-Package \cite{niftyre} which was used extensively throughout the development and testing of the method presented here.

\subsection{Variational Inference}
\vi is a method of Bayesian inference that can be used when an analytic solution for the posterior distribution does not exist.
\vi approximates the true posterior distribution with a mathematically simpler distribution that is easier to worked with. The inference process then tries to minimise the divergence between the true and approximate distributions.
Within the framework of \ift, two algorithms have been developed to apply \vi to problems with a very large number of degrees of freedom.
The first and simpler algorithm is \mgvi~\cite{knollmueller2020metricgaussianvariationalinference}:
As the name suggests, it uses a normal (Gaussian) distribution to approximate the posterior.
To find the best approximation, an iterative procedure is employed, starting from some initial position.
It estimates the covariance of the Gaussian estimate locally around the initial position with the Fisher metric of the likelihood.
To match the mean of the approximate and true posterior, the \kl between these two distributions is minimised.
Since the true posterior is not known, the \kl (or rather its derivative with respect to the posterior mean) can be approximated by drawing samples from the approximate posterior.
After the minimisation, the approximate posterior is now moved to a new position, implying that the local covariance estimate from above will have changed.
Therefore this process is repeated until some convergence criterion is fulfilled.
Ultimately, the samples drawn in the process of estimating the \kl represent samples from the best approximate posterior.
The second algorithm, \geovi~\cite{frank2021geometricvariationalinference}, builds upon \mgvi and extends it to the regime where the posterior is not approximately Gaussian. \geovi was not necessary for this work.

\subsection{Stochastic Processes}
Stochastic processes, also called random processes, are sequences of random variables which are defined in a common way.
Usually, the sequence is interpreted as some sort of evolution over time or space.
The most well-known example of a stochastic process is probably the random walk, where the next element of the sequence is the sum of the previous element and a random number.
The continuous counterpart to the random walk is the Wiener process, also called Brownian motion.
A particularly useful class of stochastic processes for probabilistic modelling is that of Gauss-Markov processes, which satisfy both the conditions of a Markov process (the next state is determined only by the current state) and a Gaussian process (the combined distribution of the sequence is a multivariate Gaussian distribution).
These processes can be used to create non-parametric models, which can be useful when the exact nature of the object to be modelled is not well-known, but its statistical properties can at least be guessed at.
This is for example the case when modelling deviations from a parametric model.
Even though their exact nature can be hard to describe (otherwise they would be part of the parametric model in the first place), their statistical properties can usually be estimated from the descriptive performance of the parametric model.
\section{Forward Model}\label{sec:model}
The forward model presented here is based on several previously developed models for individual aspects of air-shower radio emission. They were adapted and in some cases modified to be chained together in a single forward model linking the shower observables to the measured voltage and arrival time in an antenna.
For the purpose of this model, the following observables have been selected:
\begin{itemize}
\item $\Egeo$, the energy radiated by the geomagnetic emission process  
\item $\dmax$, the geometric distance from the impact point at ground to the shower maximum
\item $\theta$ and $\varphi$, the arrival direction, given by the zenith and azimuth angle
\end{itemize}
To describe the shower in relation to the observatory, it is also necessary to define and infer
\begin{itemize}
\item $\vec{x}_\text{core}$, the position of the shower core (i.e. the point where the shower axis intersects the ground),
\end{itemize}
even though it does not carry much information about the air shower.
Estimators for the energy in the \EM component as well as the depth of shower maximum can be calculated from these.

The model is split into two parts:
One part relates the shape and amplitude of the electric field pulse to the energy and distance to the shower maximum.
For this purpose, several models of air-shower radio-emission are combined and tied together.
At the highest level, the lateral signal strength distribution is calculated from $\Egeo$ and $\dmax$ using the parametrisation developed by Schlüter et al.~\cite{schlueter_2023_signal_model}.
From the resulting signal strength at each antenna, the corresponding amplitude of the electric field is calculated and used in the spectral model by Martinelli et al.~\cite{martinelli2023parameterizationofthefrequencyspectrum} to find the amplitude spectrum of the electric field.
The phase spectrum is assumed to be linear, whereby the slope encodes the arrival time of the pulse, which is determined ahead of time.
These are combined with the known polarisation pattern of air-shower emission to obtain the expected electric field at each antenna.
In parallel to the field from air-shower emission, a second field is modelled non-parametrically to absorb narrowband transmitters, which are often visible in measurements as \rfi-lines.
These fields are added and passed through the instrument response matrix to finally arrive at the time-dependent voltage measured at each antenna.

The second part of the model relates the relative arrival time of the radio pulses to the arrival direction of the air shower.
The wavefront of air-shower radio-emission can, for inclined air showers, be described by a sphere~\cite{gottowikPhD}.
The centre of the sphere corresponds to the (theoretical) emission point, assumed to be near the shower maximum.
Connecting the emission point with the position of the shower core on ground gives the shower axis.
The arrival times can be calculated from the light travel time between the emission point and the position of the antenna, taking into account the effective refractive index along that path.
An illustration of the full forward model can be found in figure~\ref{fig:flow-chart}.

\tikzstyle{obs} = [rectangle, rounded corners, text centered, draw=black, fill=gray!30]
\tikzstyle{infer} = [rectangle, rounded corners, text centered, draw=black, fill=white]
\tikzstyle{fix} = [rectangle, text centered, draw=black, fill=white]
\tikzstyle{inter} = [ellipse, text centered, draw=black, fill=white]
\tikzstyle{result} = [ellipse, text centered, draw=black, fill=gray!30]
\tikzstyle{proc} = [trapezium, trapezium left angle = 75, trapezium right angle = 105, text centered, draw=black, fill=white]
\tikzstyle{arrow} = [thick,->,>=stealth]
\tikzstyle{line} = [thick]
\tikzstyle{devline} = [thick,dashed]
\begin{figure*}
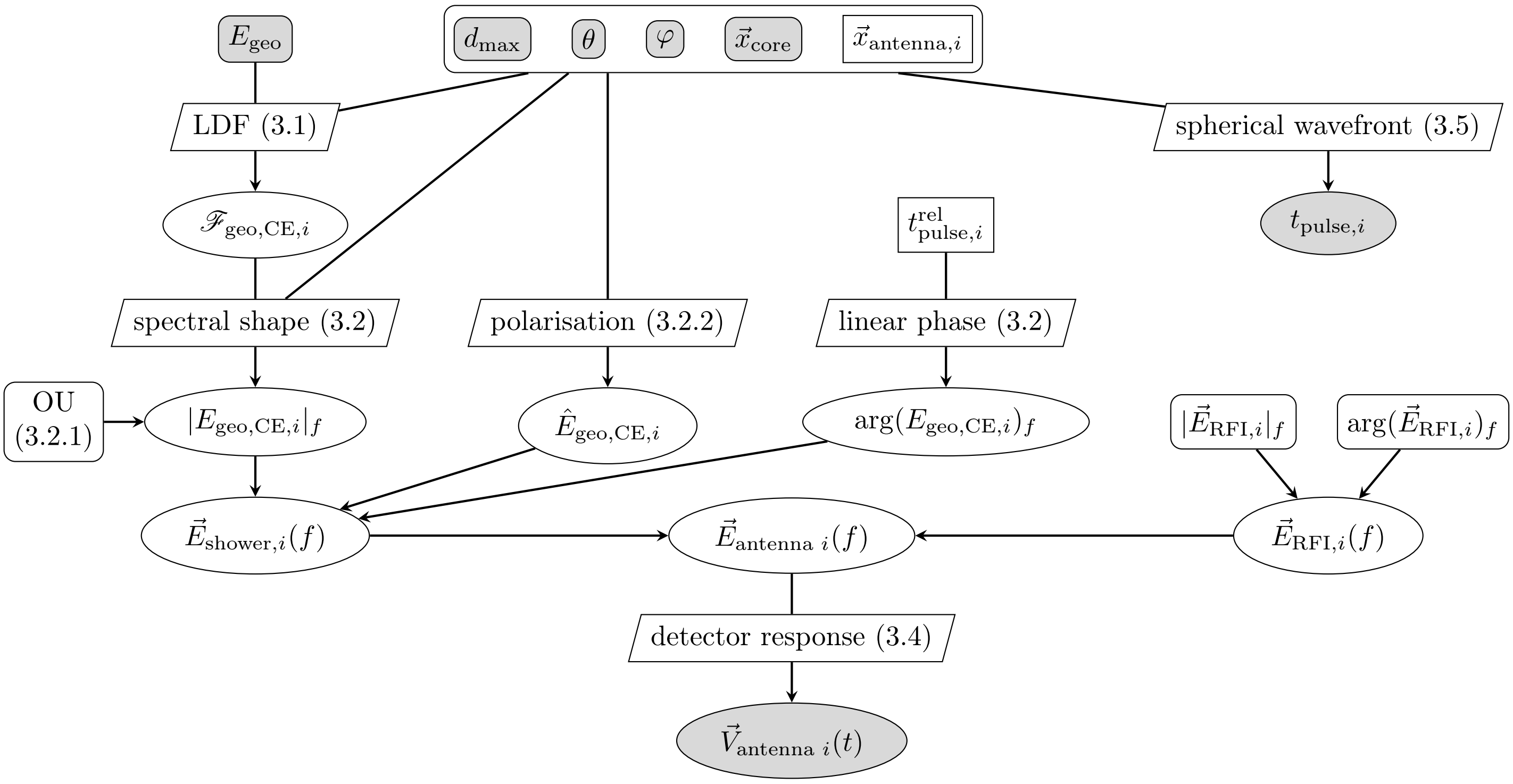

    \centering
    \tikz{
        \node(eem)[obs]{$\Egeo$};
        \node(dmax)[obs, right = of eem, xshift=1cm]{$\dmax$};
        \node(theta)[obs, right = of dmax, xshift=-0.5cm]{$\theta$};
        \node(phi)[obs, right = of theta, xshift=-0.5cm]{$\varphi$};
        \node(core)[obs, right = of phi, xshift=-0.5cm]{$\vec{x}_\text{core}$};
        \node(antennas)[fix, right = of core, xshift=-0.5cm] {$\vec{x}_{\text{antenna}, i}$};
        \node(geom)[infer, fill=none, fit={(dmax)(theta)(phi)(core)(antennas)}] {};
    
        \node(ldf)[proc, below = of eem, yshift = 0.5cm]{LDF (\ref{sec:ldf})};
        \node(f)[inter, below = of ldf, yshift = 0.5cm]{$\fluence_{\text{geo,CE},i}$};
        \draw[line] (eem) -- (ldf);
        \draw[line] ($(geom.south) - (2.3cm,0)$) -- (ldf);
        \draw[arrow] (ldf) -- (f);

        \node(spectral)[proc, below = of f, yshift = 0.5cm]{spectral shape (\ref{sec:e-field})};
        \node(spec) [inter, below = of spectral, yshift = 0.5cm] {$|E_{\text{geo,CE},i}|_f$};
        \node(ou)[infer, left = of spec, text width = 1cm, xshift = 0.5cm] {$\text{OU}$ (\ref{sec:model_deviations})};
        \draw[line] ($(geom.south) - (1.8cm, 0)$) -- (spectral);
        \draw[line] (f) -- (spectral);
        \draw[arrow] (spectral) -- (spec);
        \draw[arrow] (ou) -- (spec);

        \node(polarisation) [proc, right = of spectral] {polarisation (\ref{sec:pol})};
        \node(pol) [inter, below = of polarisation, yshift = 0.5cm] {$\hat{E}_{\text{geo,CE},i}$};
        \draw[line] (polarisation |- geom.south) -- (polarisation);
        \draw[arrow] (polarisation) -- (pol);

        \node(phase)[proc, right = of polarisation] {linear phase (\ref{sec:e-field})};
        \node(t)[fix] at (f -| phase) {$t_{\text{pulse},i}^\text{rel}$};
        \node(ph)[inter, below = of phase, yshift = 0.5cm] {$\arg(E_{\text{geo,CE},i})_f$};
        \draw[line] (t) -- (phase);
        \draw[arrow] (phase) -- (ph); 

        \node(Arfi)[infer, right = of ph] {$|\vec{E}_{\text{RFI},i}|_f$};
        \node(phirfi)[infer, right = of Arfi, xshift=-0.5cm] {$\arg(\vec{E}_{\text{RFI},i})_f$};

        \node(Esignal)[inter, below = of spec, yshift = 0.5cm] {$\vec{E}_{\text{shower},i}(f)$};
        \coordinate(centerrfi) at ($(Arfi)!0.5!(phirfi)$);
        \node(Erfi)[inter] at (Esignal -| centerrfi) {$\vec{E}_{\text{RFI},i}(f)$};
        \draw[arrow] (spec) -- (Esignal);
        \draw[arrow] (ph) -- (Esignal);
        \draw[arrow] (pol) -- (Esignal);
        \draw[arrow] (Arfi) -- (Erfi);
        \draw[arrow] (phirfi) -- (Erfi);

        \node(Eantenna)[inter] at ($(Esignal)!0.5!(Erfi)$) {$\vec{E}_{\text{antenna }i}(f)$};
        \draw[arrow] (Esignal) -- (Eantenna);
        \draw[arrow] (Erfi) -- (Eantenna);

        \node(detector)[proc, below = of Eantenna, yshift = 0.5cm] {detector response (\ref{sec:detector})};
        \node(voltage)[result, below = of detector, yshift = 0.5cm] {$\vec{V}_{\text{antenna } i}(t)$};
        \draw[line] (Eantenna) -- (detector);
        \draw[arrow] (detector) -- (voltage);

        \node(wavefront)[proc] at (centerrfi |- ldf) {spherical wavefront (\ref{sec:arrival_time})};
        \node(arrival_time)[result, below = of wavefront, yshift = 0.5cm] {$t_{\text{pulse},i}$};
        \draw[line] ($(geom.south) + (2.3cm, 0)$) -- (wavefront);
        \draw[arrow] (wavefront) -- (arrival_time);
    }
    \caption{Illustration of the forward model as a flow-chart.
    Rectangles with rounded corners signify parameters which are to be inferred (the main observables are filled grey).
    Rectangles with straight corners are parameters which are evaluated beforehand.
    Ellipses show intermediate quantities (the final prediction of the model is filled grey).
    Parallelograms indicate the model being used.
    The intermediate quantities shown here are $\fluence_\text{geo,CE}$: The energy fluence from the geomagnetic (geo) and charge-excess (CE) emission process respectively;
    $\vec{E}_\text{geo,CE}$: The corresponding electric field;
    $\vec{E}_\text{RFI}$: The electric field from narrow-band transmitters;
    Quantities that are evaluated per antenna are indexed $i$.}
    \label{fig:flow-chart}
\end{figure*}

\subsection{Lateral Signal-Strength Distribution}\label{sec:ldf}
The model being used to describe the lateral signal strength distribution of the radio emission on ground is the \ldf published by Schlüter et al. in 2023~\cite{schlueter_2023_signal_model}.
It describes the spatial signal distribution of the energy fluence from inclined air showers in only one dimension, using corrections for the early-late effect and charge-excess emission. (While the original model applies to the 30--80\,MHz band, 1,400\,m detector altitude and a magnetic field of 24\,µT as adequate for the site of the Pierre Auger Observatory, it has been shown that the model can also be adapted to other frequency bands, magnetic field strengths and observing altitudes \cite{Gulzow:2025hyc}.)
The resulting \ldf of the geomagnetic emission is rotationally symmetric in the shower plane and its shape can be described by the function
\begin{equation}
    \fGS = f_0 \left[e^{-\left[(r-r_0)/\sigma\right]^{p(r)}} + \frac{\arel}{1+e^{s (r/r_0 - r_{02})}} \right],
\end{equation}
which is the sum of a modified Gaussian (with its peak at position $r_0$, with width $\sigma$ and modified exponent $p(r)$) and a sigmoid (with relative amplitude $\arel$, shape parameter $s$, at location $r_{02}$).
These shape parameters can be described as functions of $\dmax$ (see~\cite{schlueter_2023_signal_model} and ``Adaptation'' paragraph below).
The exponent $p$ modifies the shape of the Gaussian such that the right flank can fall off less steeply than the left flank.
It is defined by:
\begin{equation}
    p(r) = \begin{cases}
        2 & r \leq r_0\\
        2 \left(\frac{r_0}{r}\right)^{b/1000} & r > r_0
    \end{cases}
\end{equation}
The absolute scale parameter $f_0$ depends on the total energy radiated in the geomagnetic emission process, the so-called ``geomagnetic radiation energy'', which is equal to the area integral of the \ldf:
\begin{equation}
    \Egeo = \int_A\fGS(r;\dmax)\mathrm{d}A = \int_0^\infty2\pi r\fGS(r;\dmax)\mathrm{d}r
\end{equation}
From this follows that the scale parameter can be calculated from the integral over the \ldf with $f_0=1$
\begin{equation}
    f_0 = \frac{\Egeo}{\int_0^\infty 2\pi r\fGS(r;\dmax,f_0=1)\mathrm{d}r}.
\end{equation}
The integral has to be evaluated numerically, whereby the upper limit of integration is capped at $5r_0$. Thus the symmetrised (1D) energy fluence can be described by the energy radiated as geomagnetic emission and the distance to the shower maximum:
\begin{equation}
    \fluence_\text{symm}(r) = \fGS(r;\Egeo,\dmax)
\end{equation}
\subsubsection*{Early-Late effects and Charge-Excess emission}
\begin{figure}
    \centering
    \includegraphics[width=0.9\linewidth]{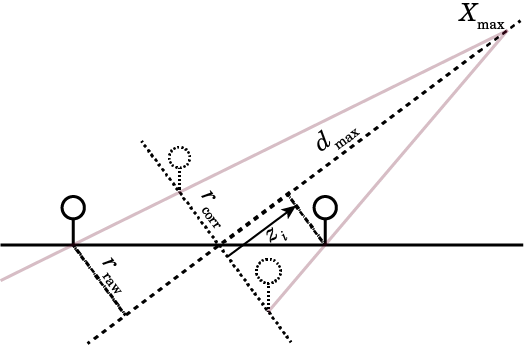}
    \caption{Illustration of the origin of the geometric early-late effect. An early observer (right) is closer to the axis and the emission region than a late observer (left).}
    \label{fig:early-late}
\end{figure}
To find the geomagnetic fluence as measured in the field, it is necessary to take into account the early-late effect.
While traditional reconstruction methods would correct for this effect, this forward model must fold in this effect.
Figure \ref{fig:early-late} shows how the geometry of inclined showers influences the apparent axis distance and energy fluence.
This can be described by the correction factors (compare~\cite{schlueter_2023_signal_model}):
\begin{equation}
    \cel = 1 + \frac{z_\text{antenna}}{\dmax}
\end{equation}
Lastly, charge-excess emission must be taken into account, which can be done by defining the charge-excess fraction
\begin{equation}
    a_\text{CE} = \sin^2(\alpha)\frac{\fluence_\text{CE}}{\fluence_\text{geo}},
\end{equation}
whereby the effect of the geomagnetic field on the geomagnetic emission is explicitly accounted for in terms of the geomagnetic angle $\alpha$ (the angle between the geomagnetic field vector and the shower axis).
This correction can be parametrised as a function of $\dmax$.
Here, the parametrisation from~\cite{Schlueter2022_1000149113} is used.
Combining these, the fluence from geomagnetic and charge-excess emission can be modelled as:
\begin{align}
    \fluence_\text{geo} &= \cel^{-2}\fluence_\text{symm}(\cel^{-1}r_\text{antenna})\\
    \fluence_\text{CE}  &= a_\text{CE} \sin^{-2}(\alpha)\fluence_\text{geo}
\end{align}
\subsubsection*{Adaptation}
The model from Schlüter et al.~\cite{schlueter_2023_signal_model}
described above has been modified in two ways in the context of this work to fit into this reconstruction method:
First, the constants of the parametrisations for the shape parameters had to be recalculated, due to a change in the definition of ``energy fluence''.
Physically, the energy fluence is defined as the amount of energy deposited in the form of radio waves on the ground per unit area.
According to Poynting's theorem, this can be calculated by time-integrating the square of the electric field generated by the air shower.
In practice, it is not possible to integrate over the whole pulse induced by the air shower, due to the background noise.
For this reason, the ``noise-subtraction'' method is typically applied (see for example~\cite{straehnz_icrc25_rd_reco}).
This method only integrates over a fixed-size signal window (100 ns in the example), regardless of whether the whole signal pulse fits inside.
This is not a great concern in practice, as the pulses that exceed this window have only small signals below the noise floor.
For the method developed here, however, it is not necessary to perform this approximation and the fluence is calculated from integrating over all time (moreover, it would add unnecessary extra steps, see also section \ref{sec:e-field}).
This has the consequence, that the \ldf found in this method is slightly wider compared to the \ldfs from Schlüter et al.~\cite{schlueter_2023_signal_model}.
Thus, it was necessary to update the parametrisations of that work with this definition of energy fluence.
For this purpose, the procedure from~\cite{schlueter_2023_signal_model} was repeated on the same simulation set but with the modified calculation of the energy fluence. (The simulation set contains $\sim 4000$ air showers simulated with CoREAS with observers positioned in a star-shape around the axis in the shower plane. For a more detailed description see table 1 "development" in~\cite{schlueter_2023_signal_model}.)
This resulted in these updated relations between the \ldf shape parameters and $\dmax$:
\begin{align}
    \sigma &= 0.181\,\unit{m}\left(\frac{\dmax}{\unit{\meter}}-5000\right)^{0.690} + 34\,\unit{\meter}\\
    b &= 190.6\exp\left(\frac{-\dmax}{40\,\unit{km}}\right) + 85.9\\
    \arel &= 0.746 + \frac{\dmax}{1447.1\,\unit{km}} + \frac{28.6\,\unit{\square\km}}{\dmax^2}\\
    r_{02} &= 0.545 + \frac{\dmax}{1339.7\,\unit{km}} + \frac{73.8\,\unit{\square\km}}{\dmax^2}
\end{align}
As expected, the only large difference is in parameter $b$, which governs the tail of the \ldf, and which has widened.
A comparison between the model adopted here and the original parametrisation can be seen in figure \ref{fig:params_ldf}.
\begin{figure}
    \centering
    \includegraphics[width=\linewidth]{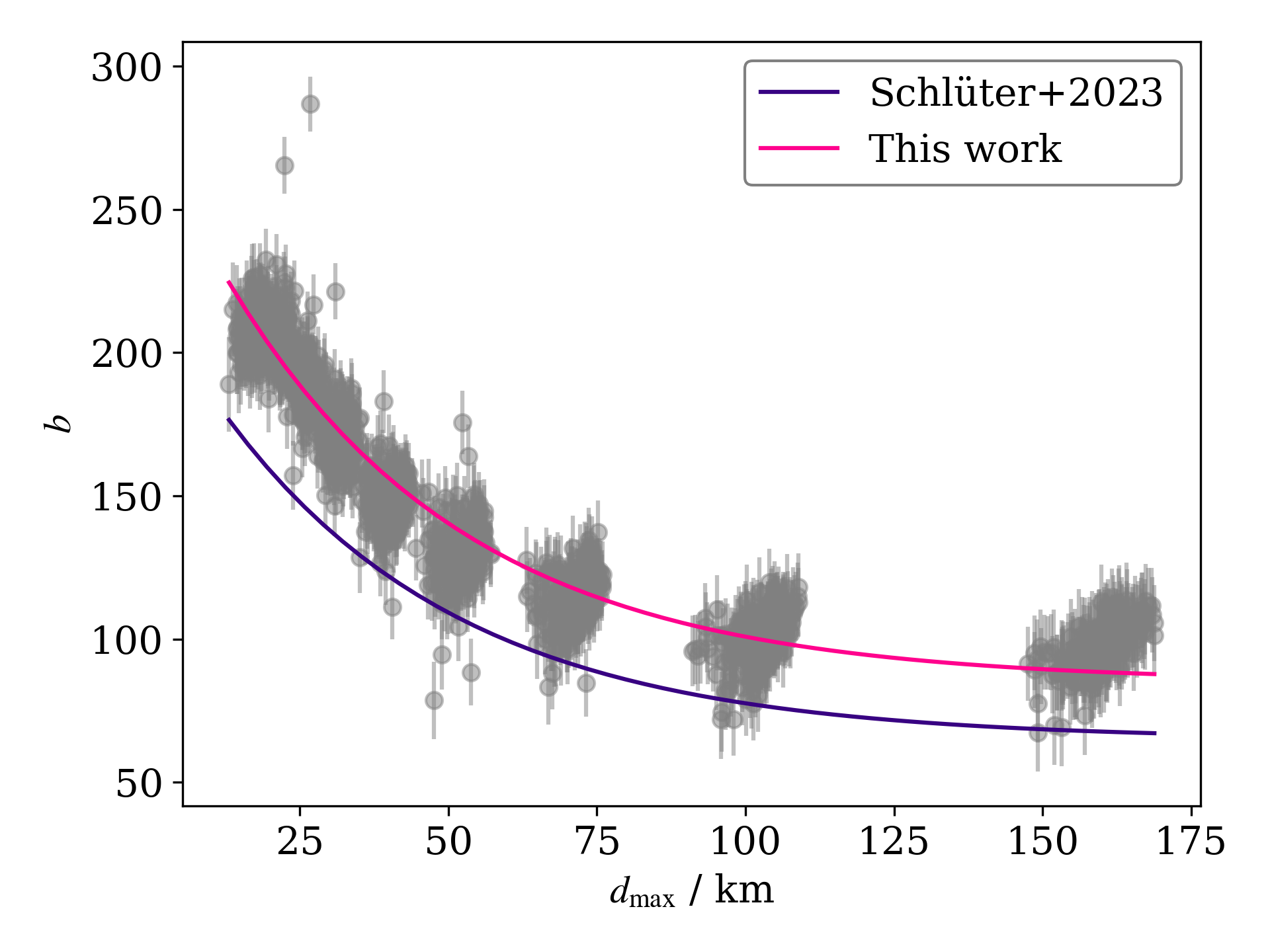}
    \caption{Change of the parametrisation of the \ldf-parameter $b$ as a function of $\dmax$. The new parametrisation is shown in pink. The original function from Schlüter et al.~\cite{schlueter_2023_signal_model} is shown in purple. The data points were obtained by fitting the simulated lateral distributions using the fluence definition used in the forward model presented here, and thus differ from the data points originally used by Schlüter et al., hence the change in the best fit.}
    \label{fig:params_ldf}
\end{figure}

Second, since our inference is based on Bayes theorem, it can and must also take into account the spread that is inherent to any empirical parametrisation, especially if it concerns statistical phenomena such as air showers.
This can be done by adding parameters to account for the deviation of any single event from the parametrisation.
The prior for this parameter then has to follow the same distribution as the scatter of this parameter around the parametrisation.
In this case the ratio between the individual parameter and its parametrisation approximately follows a normal distribution.
An example of this (again for parameter $b$) can be seen in figure \ref{fig:params_ldf_hist}.
\begin{figure}
    \centering
    \includegraphics[width=\linewidth]{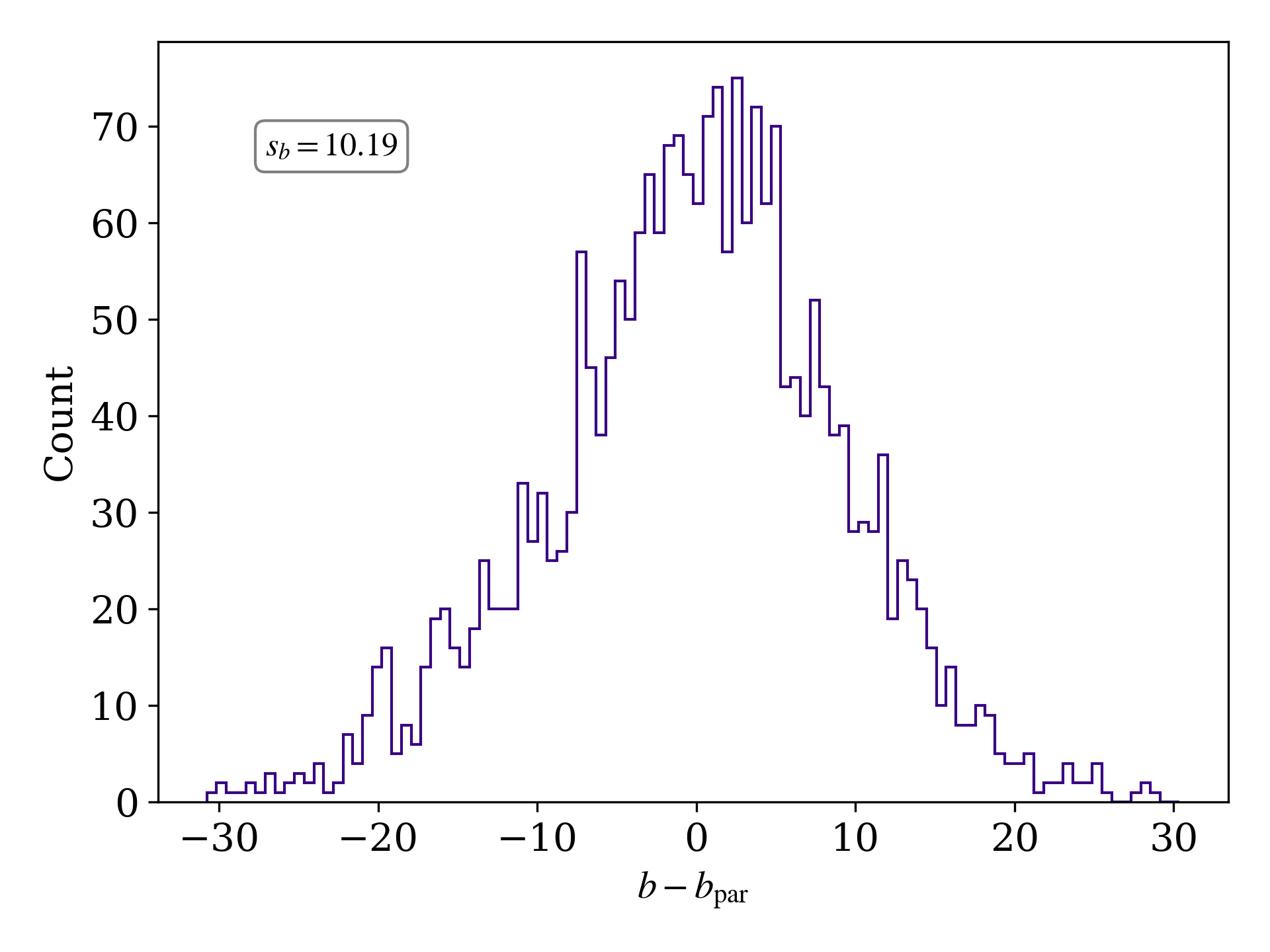}
    \caption{Histogram of the scatter around parameter $b$ from the \ldf parametrisation using the updated best fit.}
    \label{fig:params_ldf_hist}
\end{figure}
Thus, 5 multiplicative parameters are introduced: $\delta{r_0}$, $\delta\sigma$, $\delta b$, $\delta\arel$ and $\delta{r_{02}}$.
(I.e.: $\sigma = \sigma_\text{param}\cdot\delta\sigma$.)
The fluence and charge-excess fraction are treated the same, introducing another 2 parameters $\delta\fluence$ and $\delta a_\text{CE}$.
Their statistics can be seen in table \ref{tab:ldf_stats}.
\begin{table}
    \centering
    \begin{tabular}{r|ll|ll}
        \multicolumn{5}{l}{Normal distributed parameters}\\\hline
                                & \multicolumn{2}{l|}{Mean} & \multicolumn{2}{l}{Std. Dev. } \\\hline
        $\delta r_0$            & \multicolumn{2}{l|}{1   } & \multicolumn{2}{l}{\num{0.1} } \\
        $\delta\sigma$          & \multicolumn{2}{l|}{1   } & \multicolumn{2}{l}{\num{0.02}} \\
        $\delta b$              & \multicolumn{2}{l|}{1   } & \multicolumn{2}{l}{\num{0.07}} \\
        $\delta\arel$           & \multicolumn{2}{l|}{1   } & \multicolumn{2}{l}{\num{0.04}} \\
        $\delta r_{02}$         & \multicolumn{2}{l|}{1   } & \multicolumn{2}{l}{\num{1e-3}} \\\hline
        \multicolumn{5}{l}{}\\
        \multicolumn{5}{l}{Log-normal distributed parameters}\\\hline
                                & Location & ($\mu$)       & Width      & ($\sigma$) \\\hline
        $\delta\fluence$        & 1        & (\num{-5e-5}) & \num{0.01} & (\num{1e-2}) \\
        $\delta a_\text{CE}$    & 1        & (\num{-5e-3}) & \num{0.1}  & (\num{1e-1})  \\\hline
    \end{tabular}
    \caption{Prior distribution of the parameters describing deviations from the \ldf model.}
    \label{tab:ldf_stats}
\end{table}

\subsection{Electric Field}\label{sec:e-field}
The electric field pulses are modelled in the frequency domain, roughly following the model used by Welling et al.~\cite{welling2021reconstructionnonrepeatingradiopulses}.
It is generally useful to describe the complex spectrum of the radio pulses emitted by extensive air showers in terms of the amplitude spectrum and the phase spectrum (i.e. magnitude and argument of the complex number), separating amplitude and timing information.
Since it is possible to describe the electric field of an air shower macroscopically by two emission processes, the fields from geomagnetic and charge-excess emission are modelled separately.
\begin{align}
    \vec E_{i,\text{geo}}(f) &= |E_{i,\text{geo}}| e^{\arg(E_{i,\text{geo}})i} \hat E_{\text{geo}}\\
    \vec E_{i,\text{CE}}(f)  &= |E_{i,\text{CE}}| e^{\arg(E_{i,\text{CE}})i} \hat E_{i,\text{CE}}\\
    \vec E_{i,\text{shower}} &= \vec E_{i,\text{geo}} + \vec E_{i,\text{CE}}
\end{align}

\subsubsection*{Spectral Shape}\label{sec:spectral_shape}
To model the shape of the absolute spectrum, the para\-metrisation from Martinelli et al.~\cite{martinelli2023parameterizationofthefrequencyspectrum} is used.
It describes the spectrum using the exponential functions
\begin{align}
    Q(f) =& A\ 10^{m_f (f-f_0)+ m_{f2} (f-f_0)^2} \label{eq:Q} \\
    L(f) =& A\ 10^{m_f (f-f_0)},                  \label{eq:L}
\end{align}
using the quadratic ($Q$) function for the geomagnetic emission and the linear ($L$) function for the charge-excess emission.
The parameters $m_f$ and $m_{f2}$ are described in terms of the distance to shower maximum and the distance to the shower axis in units of the Cherenkov radius.

The normalisation parameter $A$ is obtained from the energy fluence determined before.
According to Poynting's theorem, the energy fluence can be obtained from the electric field by integration
\begin{equation}
    \fluence = c\epsilon_0\int_{-\infty}^\infty|\vec E(t)|^2 \mathrm{d}t = c\epsilon_0\int_{-\infty}^\infty |\vec{\tilde E}(f)|^2\mathrm{d}f,
\end{equation}
whereby the second equality follows from Parseval's theorem.
Adding that the electric field in the time-domain is real-valued and in the frequency domain band-limited, it follows that the normalisation for the field generated by geomagnetic emission can be calculated from the geomagnetic fluence using
\begin{equation}
    A_\text{geo} = \sqrt{\frac{\fluence_\text{geo}}{c\epsilon_0}\left(2\int_{f_\text{Lo}}^{f_\text{Up}}Q^2(f;A=1, m_f, m_{f2})\mathrm{d}f\right)^{-1}},
\end{equation}
with $(f_\text{Lo},f_\text{Up})$ being the band limit.
The calculation for the charge-excess emission follows similarly.
As before, the scatter of the parametrisation can and should be taken into account for $m_f$ and $m_{f2}$.
Here, these parameters work additively ($m_f = m_{f\text{param}} + \delta m_f$).
They follow a normal distribution with the parameters in table \ref{tab:E_stats}.
\begin{table}
    \centering
    \begin{tabular}{r|l|l}
        \multicolumn{3}{l}{Normal distributed parameters}\\\hline
                                   &  Mean    & Std. Dev. \\\hline
        $\delta m_{f,\text{geo}}$  &  0       & \num{2e-3} \\
        $\delta m_{f2,\text{geo}}$ &  0       & \num{5e-5} \\
        $\delta m_{f,\text{CE}}$   &  0       & \num{1e-2} \\\hline
    \end{tabular}
    \caption{Prior distribution of the parameters describing deviations from the model for the spectral slope of the E-Field.}
    \label{tab:E_stats}
\end{table}

\subsubsection*{Phase}
The phase of the spectrum is approximately linear (see \cite{Corstanje_2023}), whereby the slope depends on the position of the pulse in time.
More precisely,
\begin{equation}
    \arg(E)(f) = \phi_m f + \phi_0 = -2\pi t_\text{pulse}^\text{rel}f + \phi_0.
\end{equation}
Here, $t_\text{pulse}^\text{rel}$ denotes the position of the pulse relative to the start of the recorded waveform, while $\phi_0$ encodes the symmetry of the pulse.
The position $t_\text{pulse}^\text{rel}$ can be calculated beforehand, taking into account the delay introduced by the measurement process.
The offset $\phi_0$ must be inferred.
Since geomagnetic and charge-excess emission are modelled separately, their respective emission and propagation time must be taken into account.
Thus, the phase of the electric field is modelled using four parameters,
\begin{align}
    \arg(E_\text{geo})(f) &= (-2\pi t_\text{pulse}^\text{rel} + \delta\phi_m) f + \phi_{0,\text{geo}}\\
    \arg(E_\text{CE})(f) &= (-2\pi t_\text{pulse}^\text{rel} + \delta\phi_m + \Delta \phi_m)f + \phi_{0,\text{CE}}
\end{align}
whereby $\delta\phi_m$ denotes the difference between the predicted and inferred pulse position and $\Delta\phi_m$ the often neglected phase difference between the emission processes.

\subsubsection{Model Deviations}\label{sec:model_deviations}
Since it cannot be expected that the simple exponential functions (\ref{eq:Q}),(\ref{eq:L}) can describe the absolute spectrum in every case, an additional deviation is modelled using an integrated \ou process.
The \ou process is a Gauss-Markov process and can be defined by the Langevin equation
\begin{equation}
    \frac{\mathrm{d}OU}{\mathrm{d}x} = -a\,OU(x) + \sigma\xi(x),
\end{equation}
with its shape parameters $a$, $\sigma$ and excitation $\xi$.
The second term describes the Wiener process, which can be understood as a ``continuous random walk''.
The first term biases the \ou process towards 0, giving it a mean-returning feature which is useful to model deviations from a parametric model.
To obtain a smoother variation, one can integrate the \ou process from 0 to $x$. 
This is applied multiplicatively to the absolute spectra. Thus the amplitude spectra of the modelled electric fields in antenna $i$ are
\begin{align}
    |E_{i,\text{geo}}|(f) =& Q(f;\vec k) \left(1 + \int_0^f OU(\xi_{i,\text{geo}}(f'),\vec j)\mathrm{d}f' \right) \\
    |E_{i,\text{CE}}|(f)  =& L(f;\vec k) \left(1 + \int_0^f OU(\xi_{i,\text{CE}}(f'),\vec j)\mathrm{d}f'  \right),
\end{align}
with $\vec k = (A_{i,\text{geo/CE}},r_i,\dmax)$ and $\vec j = (\sigma, a)$ the parameters of the modelled spectrum and \ou respectively.
Note that the excitation $\xi$ is different for every antenna and emission process, so that the corresponding deviations are inferred separately.
An illustration of three possible realisations of the \ou process can be seen in figure \ref{fig:ou}.
\begin{figure}
    \centering
    \includesvg[width=\linewidth]{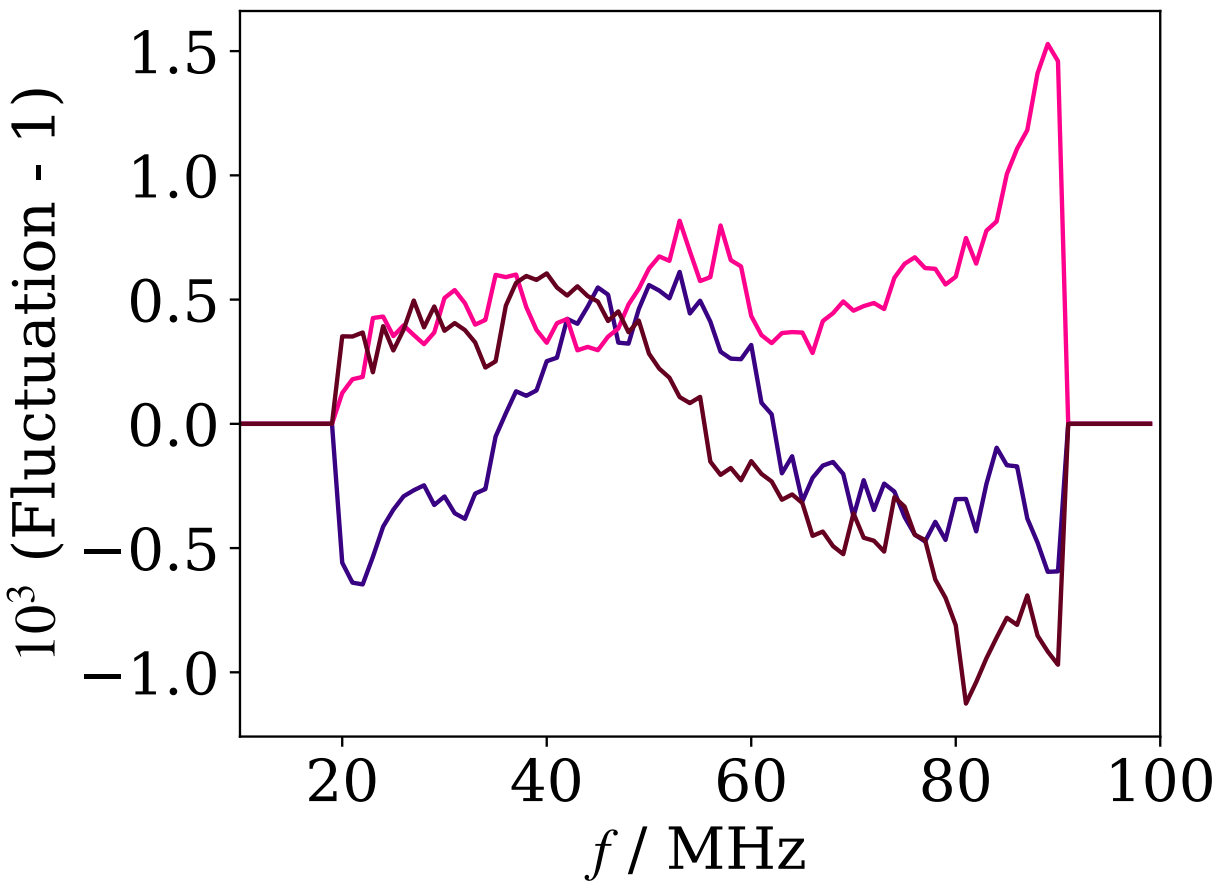}
    \caption{Three possible examples of realisations of the integrated \ou process (here in the $20$ - $\qty{90}{MHz}$ band). Notice, that by picking random realisations, the deviation is usually only on the permil level. This is intentional to discourage these deviations unless the data strongly implies them.}
    \label{fig:ou}
\end{figure}

\subsubsection{Polarisation}\label{sec:pol}
It is well-known that the geomagnetic emission is polarised in the negative $\vxB$ direction (with $\vec v$ the propagation direction of the shower and $\vec B$ the geomagnetic field vector) and the charge-excess emission is polarised radially towards the shower core on ground \cite{HUEGE20161} (see also figure \ref{fig:polarisation}).
Knowing that both processes are by themselves linearly polarised, the unit vectors of the fields are:
\begin{align}
   \hat E_\text{geo} = -\frac{\vxB}{||\vxB||} & &
   \hat E_{i,\text{CE}} = \frac{\vec x_\text{core} - \vec x_i}{||\vec x_\text{core} - \vec x_i||},
\end{align}
where $\vec{x}_\text{core}$ is the position of the shower core and $\vec{x}_i$ the position of the antenna.
Deviations from this model are accounted for by setting a normal prior on the polarisation angle with a width of 5\degree.
\begin{figure}
    \centering
    \begin{subfigure}[t]{0.23\textwidth}
        \includegraphics[width=\linewidth]{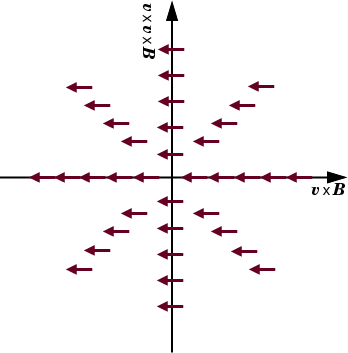}
        \caption{Geomagentic Emission}
    \end{subfigure}
    \begin{subfigure}[t]{0.23\textwidth}
        \includegraphics[width=\linewidth]{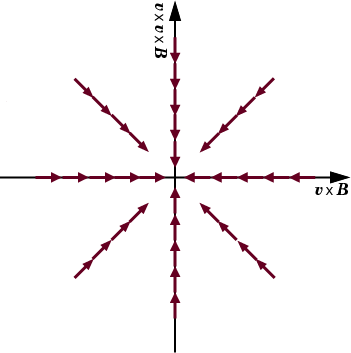}
        \caption{Charge-Excess Emission}
    \end{subfigure}
    \caption{Illustration of the polarisation of the two macroscopic emission processes.
    The polarisation is shown in the $\vec{v}\times\vec{B}$ -- $\vec{v}\times\vec{v}\times\vec{B}$-plane, where $\vec{v}$ is the propagation direction of the shower and $\vec{B}$ is the geomagnetic field vector is the geomagnetic field vector.}
    \label{fig:polarisation}
\end{figure}

\subsection{Narrowband RFI}\label{sec:rfi}
In most situations, the detection will not happen in a radio-quiet zone, which means that the measured voltage in the antenna will also contain the signal from narrow-band transmitters.
As this signal also passes through the detector it is prudent to include it in the measured electric field.
Since these are (more or less) mono-frequent transmitters, it suffices to model the amplitude of a possible RFI line in each frequency bin with a suitable prior distribution.
This distribution must on the one hand have a mode very close to zero and on the other hand a reasonable density at very large amplitudes.
In this work, an inverse $\Gamma$ distribution has been chosen to fulfil these properties.
The scale parameter is chosen such that the distribution has a median of \qty{1e-5}{\uV\per\meter\per\MHz} with a shape parameter of 0.3. Three possible realisations of this can be seen in figure \ref{fig:rfi}.
The phase for these RFI lines is unknown and should therefore be inferred from a uniform distribution within $[0,2\pi)$.
For reasons of numerical stability a normal distribution with width $2\pi$ was used.
Since it is not clear that every RFI line should come from a single transmitter, the RFI is modelled separately for both measured polarisations.
Thus, the electric field due to narrowband RFI can be stated as:
\begin{align}
    \vec E_\text{RFI}(f_i) =& \Gamma^{-1}(\xi_{i,\theta},a,m) e^{\phi_{\text{pol},\theta}i} \hat \theta +\\
    & \Gamma^{-1}(\xi_{i,\phi},a,m)e^{\phi_{\text{pol},\phi}i} \hat \phi
\end{align}
\begin{figure}
    \centering
    \includesvg[width=\linewidth]{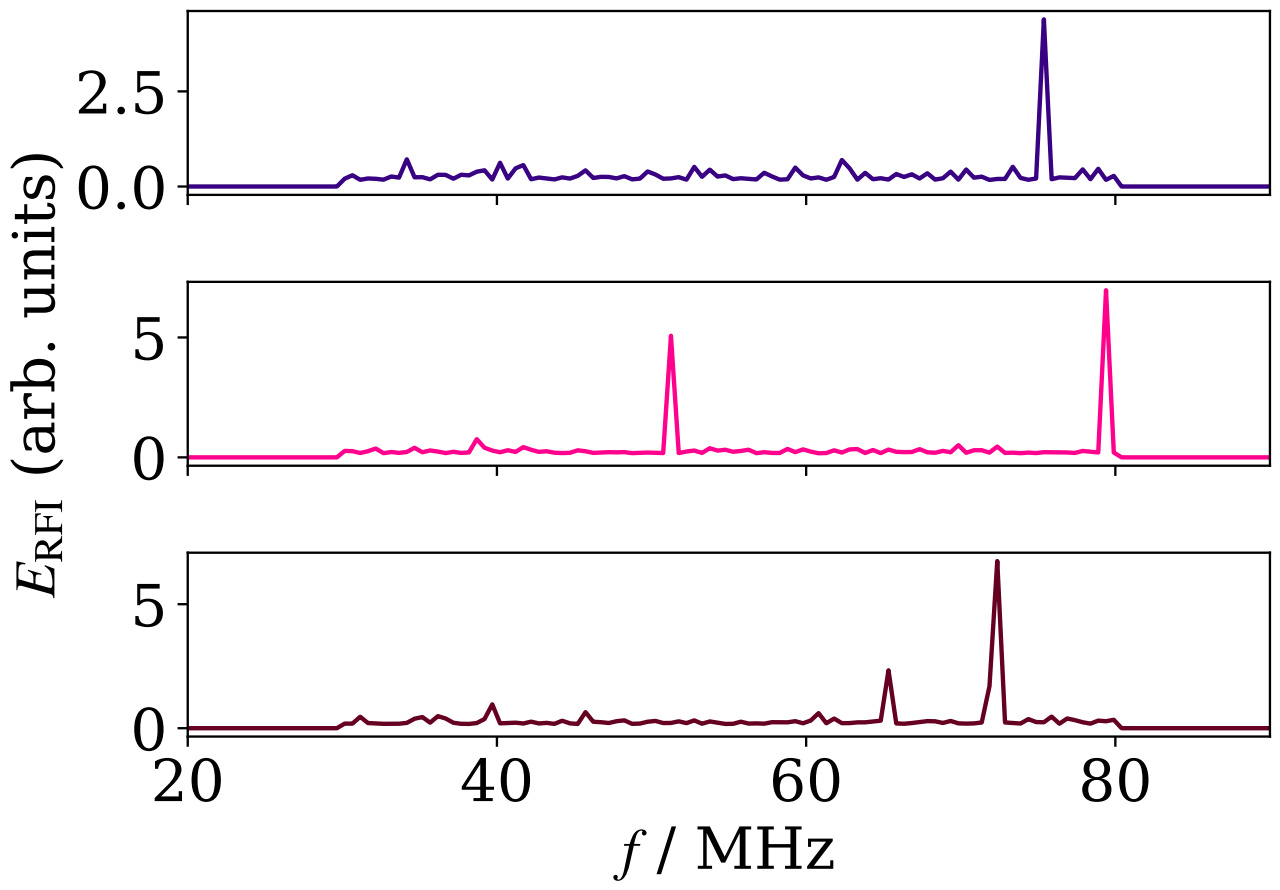}
    \caption{Three examples of possible realisations of the modelled RFI amplitudes (here in the $30$ - $\qty{80}{MHz}$ band). Different realisations can have differing number, position and strength of narrow-band transmitters.}
    \label{fig:rfi}
\end{figure}

\subsection{Detector}\label{sec:detector}
In comparison to the previous model steps, describing the measurement process in the detector is very straight-forward.
The measured voltage induced in an antenna by an external field can be described in the frequency domain by the complex multiplication of a response operator $\hat{H}_f$:
\begin{equation}
    \vec{V}(f) = \hat{H}_f \cdot \vec{E}(f).
\end{equation}
Under the far-field approximation (i.e. $E_r = 0$) this reduces to the  matrix equation
\begin{equation}
    \begin{pmatrix} V_1 \\ V_2 \end{pmatrix}(f) = \begin{pmatrix} H_1^\theta & H_1^\phi \\ H_2^\theta &  H_2^\phi \end{pmatrix}_f \begin{pmatrix} E_\theta \\ E_\phi \end{pmatrix}(f),
\end{equation}
where $H_i^x$ is the complex-valued vector effective length of the antenna and can be simulated or measured.
The characteristics of the analogue chain, i.e., the effect of the measurement electronics, can also be described by complex multiplication and can therefore be included in the matrix $\hat H$.
It depends on the frequency and encodes the frequency dependent gain as well as dispersion of the detector (typically dominated by the antenna response).
The final description of the spectrum of the measured voltage in channel $i$ then reads:
\begin{equation}
    V_i(f) = \hat H_i(f) \cdot \left[\vec E_{i,\text{geo}} + \vec E_{i,\text{CE}} + \vec E_{i,\text{RFI}}\right](f)
\end{equation}
Using a \fft this is transformed into the time domain to obtain the modelled voltage time-traces used for inference.

\subsection{Arrival Time}\label{sec:arrival_time}
Simultaneously to the E-Field traces, the arrival time of the pulses is also used to determine the arrival direction of the air shower.
As can be seen in \cite{gottowikPhD} the wavefront of inclined \eass can be approximated as a section of a sphere. Then the arrival time at antenna $i$ ($t_i$) at position $\vec x_i$ is given by
\begin{equation}\label{eq:spherical_wavefront}
    t_i = t_0 + ||\vec x_i - \vec x_\text{emission}|| c^{-1}n_\text{eff},
\end{equation}
taking into account the effective refractive index of the atmosphere $n_\text{eff}$. This can be calculated with the averaging integral
\begin{equation}
    n_\text{eff} = \frac{1}{||S||}\int_S n(h) \mathrm{d}S = 1/r \int_0^r n(h(s))\mathrm{d}s
\end{equation}
over the refractive index following the path ($S$) of the radiation, where $r$ is the individual distance to the emission region per antenna.
The emission region can also be expressed in terms of the position ($\vec x_\text{core}$) and arrival direction ($\theta$, $\phi$) of the shower and the distance to the emission region along the shower axis, which in turn relates to $\dmax$, thus linking this part of the inference to the inference of the electric field.
To avoid the extra parameter $t_0$, the unknown time of emission, which cannot be reasonably calculated ahead of time, the arrival times are modelled relative to the arrival time at the first antenna that is considered.
This approach has the disadvantage that it limits the available data to those antennas, where the pulse can clearly be identified over the noise floor.
The alternative is modelling the arrival time into the phase of the modelled electric field.
While desirable, it is, unfortunately, numerically hard to implement:
Radio detectors have a limited band width, which introduces a ``ringing'' effect in the measured voltage over time, i.e. the measured pulse consists of several minima and maxima.
This makes it hard to find a gradient that moves the pulse from one maximum to another.
The problem arises if the modelled pulse position is not yet converged to the correct position, but the maxima and minima already align.
Even though the amplitudes of the extrema will still be far off, moving the pulse slightly in either direction, would move the maxima toward minima and vice versa, which results in a much less likely solution.
As a consequence, the gradient points backwards to the incorrect pulse position.
Thus, it is difficult to find a formulation of the pulse time that allows for the necessary gradient to move the pulse directly from a secondary maximum introduced by the band-limits to the correct position.

\section{Reconstruction}
To reconstruct the parameters of extensive air showers using \vi and the model described above it is first necessary to prepare the data.
This forward model only goes as far as measured voltage, so the \adc counts must be converted, which is trivial.
Then, the antennas that qualify for inference must be selected.
This is done by a simple cut on the \snr.
The \snr is calculated by comparing the maximum amplitude inside a predefined signal window to the standard deviation in a noise window.
To avoid too much influence from aliasing effects due to the \adc, the threshold is set to 3.
(This is comparable to the threshold of 10 in the \snr of the energy fluence used in conventional reconstruction methods, see for example \cite{straehnz_icrc25_rd_reco}).
Only air showers where 5 or more antennas qualify for reconstruction are attempted.
The calculated standard deviation of the noise per channel will later be used in the likelihood.
Lastly, the instrument response must be determined per antenna.
Since the direction dependent response pattern of the antenna is usually only available in tabulated form and only changes minimally for small changes in the direction, it is not practical to do this during the inference.
While the measured voltage traces enter the reconstruction directly, the arrival times must first be determined.
This is done by finding the largest positive peak measured by either channel.
To accurately determine the timestamp of this peak, the trace should be upsampled sufficiently, so that the error introduced by the finite binning is significantly smaller than the error introduced by noise and the finite resolution of the detector clock. 

\subsection{Likelihood}
While constructing the likelihood, it is necessary to identify the possible sources of noise embedded in the measured voltage.
These are mainly: The galactic background, narrowband transmitters,  and electronics noise.
Only two of these must be considered here, as narrowband transmitters are already modelled explicitly (see section \ref{sec:rfi}). 
Electronics noise is thermal noise and can therefore be expected to follow a normal distribution.
The galactic background is approximately constant over the typical band of existing large scale radio detectors (usually around 30-80 MHz) and can also be considered white noise, following a normal distribution.
The combined likelihood is therefore also approximately Gaussian.
In practice this means that the standard deviation of the voltage per antenna used in the calculation of the \snr can be used to build the diagonal covariance matrix of the Gaussian likelihood.

The likelihood of the arrival time is also approximated by a Gaussian. Here the width of the distribution is given by several contributions, including clock jitter and an \snr dependent uncertainty of the measurement of the peak position following \cite{glaser_phd_thesis}.
Then the total likelihood has the form
\begin{align}
    &-2\log(\mathscr{L}) =\nonumber\\
    &\ \ \ \ \ \ \ \sum_{a=1}^{N_\text{antenna}} \sum_{i=1}^{2} \sum_{j=1}^{N_\text{sample}} \left(\frac{V^\text{d}_{(a,i,j)} - V_{i}(\vec\xi, \vec x_a, t_j)}{\sigma_{V,(a,i)}}\right)^2 \nonumber\\
    &\ \ \ \ \ \ \      + \sum_{a=2}^{N_\text{antenna}} \left(\frac{[t^\text{pulse}_a-t^\text{pulse}_1]-[t(\vec\xi, \vec x_a) - t(\vec\xi, \vec x_1)]}{\sigma_{t,a}}\right)^2\nonumber\\
    &\ \ \ \ \ \ \      + C,
\end{align}
where $a, i$ and $j$ run over the antennas, channels and measured voltage samples respectively; $V^{d}_{(a,i,j)}$ and $t^\text{pulse}_{a}$ are the measured voltage and pulse times for antenna $a$ (and channel $i$, sample $j$); $\sigma_{V,(a,i)}$ and $\sigma_{t,a}$ are the widths of their distributions; $V_{i}(\vec\xi, \vec x, t)$ and $t_i(\vec\xi,\vec x)$ are the modelled voltage and arrival time at point $\vec\xi$ in the parameter space; and $C$ contains the appropriate constant terms.
This is a simplification, as no off-diagonal terms of the covariance are used due to computational constraints (see also \ref{sec:discussion:likelihood}).

\subsection{Prior Information}
Using Bayesian inference has the great advantage of directly taking into account prior knowledge.
Given the correct prior information, a Bayesian analysis can quantify uncertainties rigorously and accurately.
Our prior knowledge of the physics processes involved in air shower radio emission is already encoded as prior information in the forward model (see sections \ref{sec:ldf} and \ref{sec:spectral_shape}).
This leaves only the main observables to be considered.
For them it would be nice to have an independent estimate, that could be used to define their prior distribution, which unfortunately is not possible in the case of extensive air showers.
Even though two estimates may come from two physically independent detectors, they see the same probabilistic air shower, making them stochastically dependent.
Thus, an uninformative prior should be chosen, which makes the uniform distribution an obvious choice.
For the electromagnetic energy and the distance to the shower maximum, a uniform prior in logarithmic space is used:
$\log_{10}(\Eem/\text{eV}) \sim U(15, 25)$ and $\log_{10}(\dmax/\text{m}) \sim U(4, 8)$.
When setting the uniform prior for the azimuth angle, its $2\pi$ periodicity must be taken into account.
To ensure a large enough phase space outside of the canonical (0, $2\pi$) range, the prior for the azimuth has been set to
$\varphi \sim U(-\pi, 3\pi)$.
Since this reconstruction method concerns itself with only the narrow range of inclined air showers ($65^\circ < \theta < 85^\circ$), setting the zenith angle to its canonical range is acceptable: $\theta \sim U(0, \pi)$.
Estimators obtained from other detector types can nevertheless be used (and should be) to set the initial position for the variational inference.

\subsection{Variational Inference}
The \mgvi algorithm is applied using the likelihood of the voltage traces and the arrival times simultaneously.
It is performed with 64 samples as a balance between precision of the approximate posterior and computation time.
(Due to the symmetry of the normal distribution, only 32 samples need to be generated, the others are constructed via antithetic sampling, see~\cite{knollmueller2020metricgaussianvariationalinference}.)
The algorithm is continued for at least 5 iterations and until one of these conditions apply:
\begin{itemize}
    \item The reduced $\chi^2$ is below 1.05 for at least 3 consecutive iterations
    \item The reduced $\chi^2$ decreases by less than $10^{-3}$ between iterations
    \item 40 iterations have been reached
\end{itemize}
The resulting samples from the posterior distribution give access to the reconstructed $\Egeo$, $\theta$, $\varphi$ and $\dmax$ and their uncertainties through their mean and standard deviation.
To obtain the energy of the \EM component of the air shower (which is the desired observable in most cases and can be easily compared in a performance study), one can calibrate the reconstructed geomagnetic energy ($\Egeo$) and the position of the shower maximum ($\dmax$) to the \EM energy following the procedure from Glaser et al.~\cite{glaser2016simulation}:
In this two-step process, the geomagnetic radiation energy is first corrected for dependences on the angle between the air shower direction and the geomagnetic field as well as the air density at the shower maximum, which can be obtained from the atmospheric model with the arrival direction and $\dmax$ (equation (5.3) in \cite{glaser2016simulation}).
Then, this corrected geomagnetic radiation energy ($S_\text{geo}$) can be calibrated to the electromagnetic energy with $\Eem = \SI{10}{\exa\electronvolt} (S_\text{geo}/S_{19})^{1/\gamma}$ (equation (5.4) in \cite{glaser2016simulation}).
Here, $S_{19}$ can be interpreted as the geomagnetic radiation energy of an air shower with electromagnetic energy $\SI{10}{\exa\electronvolt}$ for which both correction factors are unity.
The power law index $\gamma$ is expected to be close to 2, since the radiated field scales with the electromagnetic energy, and thus the radiated power with the square of the energy.
As the way the geomagnetic radiation energy is estimated from measurements has direct influence on the density correction and $S_{19}$, the calibration constants obtained by Glaser et al.~\cite{glaser2016simulation} and Schl\"uter et al.~\cite{schlueter_2023_signal_model} could not be used and the calibration was performed again on the estimator obtained here. (Where comparable, the change in parameters was less than 5\%)

\section{Performance Study}
To test and demonstrate the performance of the reconstruction method described above, it was applied to a dataset of simulated air shower events.

\subsection{Simulated Dataset}\label{sec:simulations}
The simulation library used for this study is the same that has been used by Schlüter~et~al.~\cite{schlueter_2023_signal_model}.
It consists of $\sim 8000$ CoREAS \cite{huegeCoREAS} simulations of inclined extensive air showers ($\theta > 65^\circ$) from ultra high energy cosmic rays ($E_\text{CR} > 10^{18.5}\unit{\electronvolt}$).
A detailed summary of the input parameters is shown in table \ref{tab:sim_inputs}.
The site parameters were chosen to simulate the situation at the Pierre Auger Observatory, including the elevation of $\sim 1400$\,m and the appropriate atmosphere and geomagnetic field.
The simulated antenna positions were taken from a triangular grid with $1.5\unit{\km}$ spacing.
This simulation set is distinct from the set that was used for the reparametrisation of the \ldf (see section \ref{sec:ldf}).
The energy calibration described above was performed only on the first half of the simulation set, leaving the second half as a pure validation set.
Because of the limited statistics (both the simulations as well as the inference are computationally expensive), and because the validation set behaved identically to the whole within rounding errors, the whole library was used for the interpretation of the performance study.
\begin{table}
    \hspace*{-0.3cm}
    \begin{tabular}{l|ll}
        Primary particle & p, He, N, Fe & (1:1:1:1) \\
        Primary energy &  $10^{18.4}$ -- $10^{20.1}\unit{\electronvolt}$ & (uniform in $E^{-1}$) \\
        Zenith angle & 65\degree -- 85\degree & (uniform in $\sin^2\theta$)\\
        Azimuth angle &  0\degree -- 360\degree & \\
        Interaction models & \multicolumn{2}{l}{QGSJETII.04, UrQMD} \\
    \end{tabular}
    \caption{Parameters of the simulation library used for the performance study.}
    \label{tab:sim_inputs}
\end{table}

\subsection{Detector Simulation}
The CoREAS electric fields were processed to simulate measurements using the \Offline software of the Pierre Auger Observatory~\cite{radioOffline}.
In contrast to the simulation of, for example, particle detectors, this is a very straight-forward processes consisting of only 4 steps per antenna:
Applying the appropriate low-pass filter and resampling to the instrument's sampling rate (in this case $\qty{250}{MHz}$);
applying the instrument response (essentially the same step as described in the model in section \ref{sec:detector}, here the directivity pattern and analogue chain for the SALLA antennas of the radio detector of the Pierre Auger Observatory are used);
optionally rescaling and quantising to \adc counts;
and finally adding noise.
Since the data acquisition is typically decentralised, the exact offset between the time series recorded by the antennas is not known.
To simulate the possible synchronisation achievable using a reference transmitter (``beacon'', compare \cite{beacon_calibration}), a random offset from a normal distribution with width $\SI{1}{\nano\second}$ is added.
The resulting data set closely resembles real measurements and is then reconstructed using the steps described above.
The quality of the reconstruction can then be assessed by comparing it to the known ground truth.

Two different ways of adding noise to the measurement were used and subsequently compared.
To understand the intrinsic constraining power of the method, white noise is added to the simulated signals without converting to \adc counts.
While not being a realistic representation of the measurement process, this has the key advantage that the likelihood is exactly known.
Thus it demonstrates the the best possible reconstruction that can be achieved with a certain model if the measurement process was precisely understood.
It can also serve as a sanity check by showing that the model for \rfi lines (described in section~\ref{sec:rfi}) is well behaved in the absence of \rfi.
To find the expected reconstruction quality in a realistic scenario, measured noise from a prototype of the Radio Detector of the Pierre Auger Observatory is added to the \adc counts.
In this scenario the method has to contend with two additional difficulties: The likelihood of the measured signal can only be described approximately and the conversion to \adc counts quantises the measured values to 10 bit integers.
This aliasing effect is only visible in signals with a low \snr but can interfere with the convergence of the \vi algorithm.
Ultimately, the reconstructions with both type of noise lead to very similar results (less than 10\% difference in bias and resolution), showing that the way the noise was modelled did not impact reconstruction performance.
For that reason, only the results from reconstructions with measured noise will be shown, as those test the most realistic scenario.

To find a suitable guess of the observables to initialise the inference, the reconstruction of another detector type was simulated by introducing a deviation to the ground truth and using that as the ``reconstructed estimator''.
More specifically, the arrival direction is smeared out using a normal distribution with width 0.5\degree, the core position with 150\unit{m} and the primary energy with 10\%.
From there, the shower maximum and subsequently $\dmax$ can be estimated.
Since the mass of the primary particle is not known, the distance is averaged between the estimators for proton and iron nucleus induced showers.
The antenna response pattern, which enters in the detector response, is evaluated at this initial position.

\begin{figure*}
    \centering
    \includesvg[width=\linewidth]{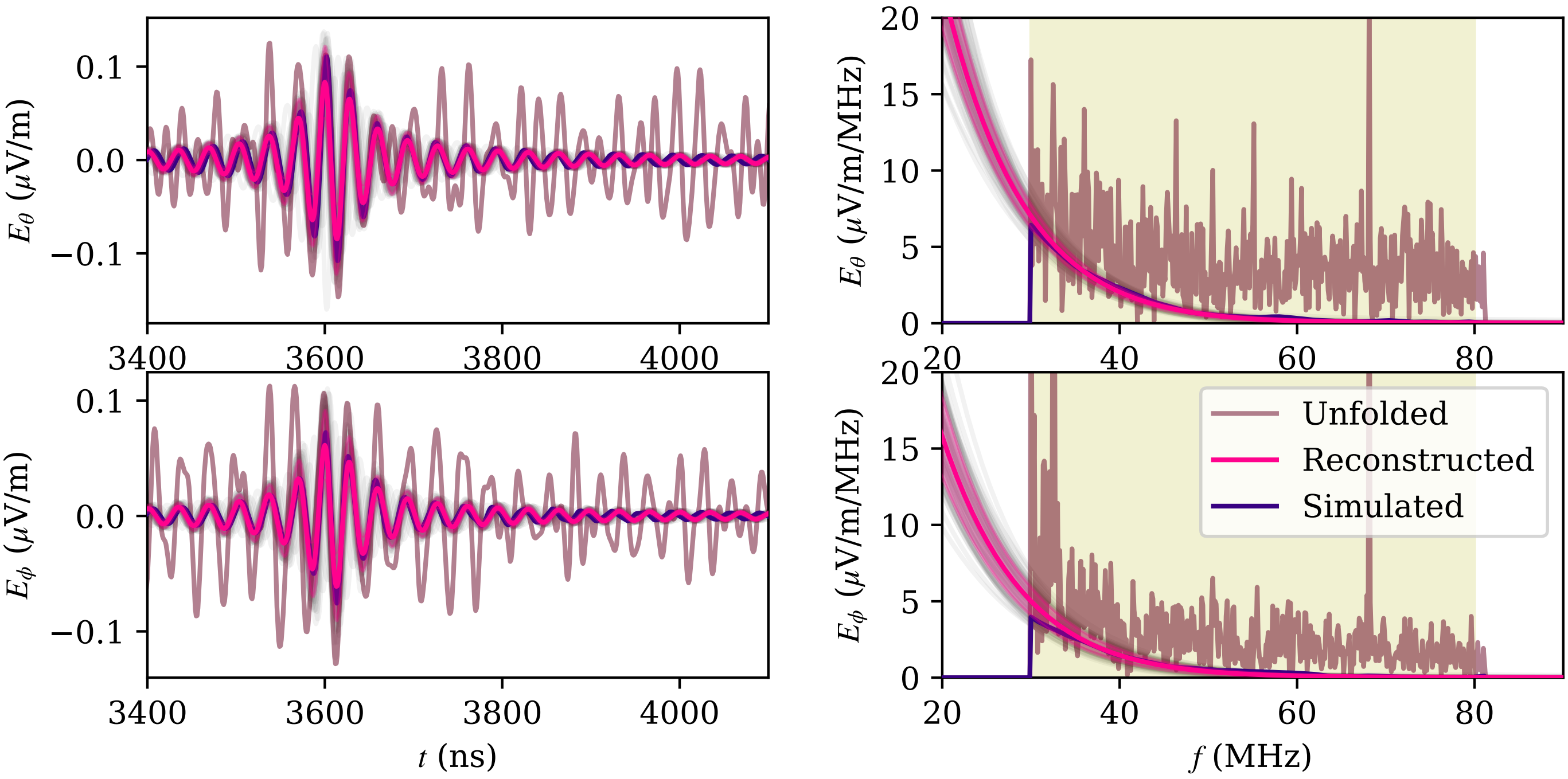}
    \caption{Example of the reconstruction of the electric field for a low signal station. The left column shows the waveform of the field, the right column shows the absolute spectrum. The top row shows the $\theta$-polarisation, the bottom row the $\phi$-polarisation. The simulated ground truth is shown in blue. A simple unfolding approach in brown shows the impact of the added noise on the electric field. The pink lines show the result of the reconstruction presented here. The grey lines show each individual posterior sample, the bands indicate the 1 $\sigma$ credible interval. The area highlighted in olive is the pass band of the simulated detector.}
    \label{fig:efield}
\end{figure*}

\subsection{Reconstruction Efficiency}
Determining the efficiency of the reconstruction was complicated by an unfortunate behaviour of the underlying framework for hardware acceleration, JAX~\cite{jax}.
This framework makes use of a compilation cache, which slowly fills up the working memory.
The API to empty this cache is unfortunately only sometimes working as intended.
As a result $\sim 25\%$ of reconstructions were aborted due to an out-of-memory condition.
We have investigated the aborted reconstructions with respect to the shower parameters, and found that they follow the same distribution as the simulated dataset, indicating a random distribution, with one exception:
Simulated events with very high inclination ($\theta > 80^\circ$) are slightly more likely to be aborted by exceeding the memory limit.
This is easily explained, as these events have the highest number of simulated antennas and thus the highest expected usage of memory.
Having a high number of antennas also means, that the reconstruction is on average better.
Thus, if the aborted reconstructions effect the the performance study, then only to the extent, that some high quality reconstructions are begin excluded.
For this reason, the following findings remain valid.

In some cases, the algorithm can return a solution where the fields converge to 0.
Under certain very unfavourable circumstances, this can be the most likely solution:
If the forward model does not reproduce the data well enough early on, especially with small signals and high noise, the difference between the data and a zero field can be less than the difference between the data and the modelled field.
The gradient can then point to ``there is no air shower'' as the most likely solution, even if the forward model could theoretically reproduce the data.
These edge cases are easily identified, because they reconstruct a very low energy.
They can thus be removed, by setting a plausibility cut on the energy, safely below the lowest expected energy measurement.
Since the antenna spacing assumed in this study is \qty{1.5}{km}, the expected energy threshold is on the order of $10^{18}$\,eV (compare~\cite{Schlueter2022_1000149113}), so a cut was set one order of magnitude lower at $10^{17}$\,eV.
To remove the remaining outliers, it was decided to only keep the top 97\% of reconstructed events, based on reconstruction quality according to their $\chi^2$-probability.
The full statistics are set out in table~\ref{tab:stats}.

\begin{table}[]
    \centering
    \begin{tabular}{r|c|ll}
                           & Number & \multicolumn{2}{l}{Remaining} \\ \hline
        Simulated          &   7972 &      & (100\%) \\
        $<5$ antennas      &   3005 & 4967 & (62\%) \\
        Aborted            &   1832 & 3135 & (39\%) \\\hline
        Finished           &   3135 &      & (100\%) \\
        Implausible Reconstruction &    138 & 2997 & (96\%) \\
        Best 97\%          &    104 & 2893 & (92\%) \\\hline
    \end{tabular}
    \caption{Statistics of events in the performance study. The upper half details how many simulated were selected for reconstruction, the lower half shows the post-reconstruction quality cuts.}
    \label{tab:stats}
\end{table}

\subsection{Electric Field and Energy Fluence}
\begin{figure}
    \centering
    \includegraphics[width=\linewidth]{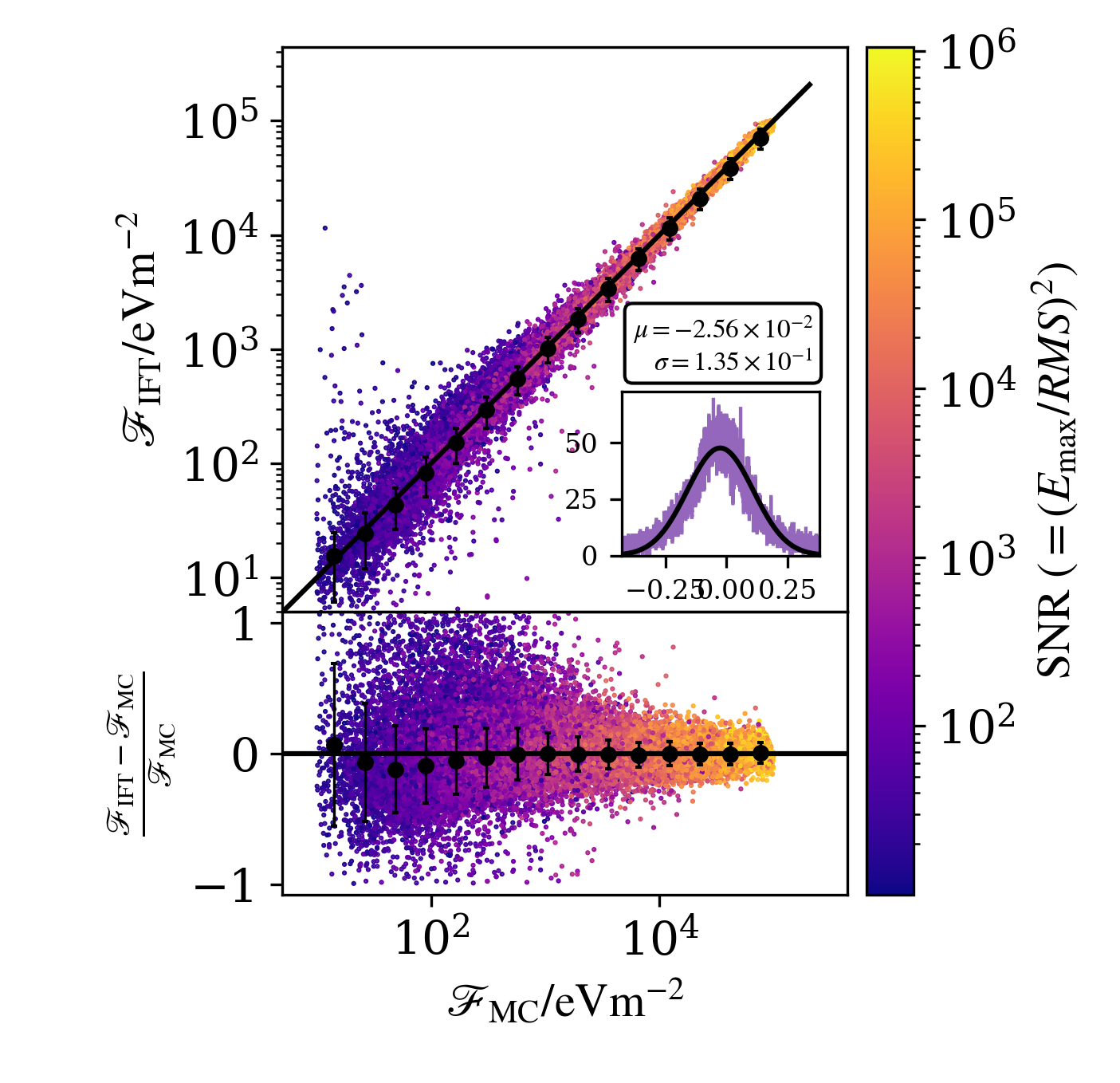}
    \caption{Comparison of the reconstructed energy fluence to ground truth.
    The lower part of the plots show the relative deviation of the reconstructed fluence.
    The insets show a histogram of that deviation with a Gaussian fit. Colours indicate the signal to noise ratio.
    The profile (black) shows the binned median and 68th percentile of the dataset. }
    \label{fig:fluence}
\end{figure}

An example of the reconstruction of the electric field can be seen in figure~\ref{fig:efield}.
The example shown here is from an antenna with comparatively small signal.
Nevertheless, it can be seen that the shape of the electric field pulse is well reconstructed within the uncertainties.
The reconstruction performance of the energy fluence can be seen in the comparison plot in figure~\ref{fig:fluence}.
From the relative deviation plot it is clear, that higher fluences are reconstructed more precisely, which is to be expected.
There are also slight biases for low fluences and some outliers.
Here, noise power is mistakenly attributed to the signal or vice versa, which only has effects near the threshold, where the \snr is low.
This is unlikely to have an effect on the overall reconstruction, which will be dominated by antennas with high energy fluence.
Gaussian fits to the relative deviation of the reconstructed fluences show an overall bias of 1.2\% towards underestimation and a resolution of 14\%.

\subsection{Electromagnetic Energy}
In figure~\ref{fig:Eem} the reconstructed electromagnetic energy is compared to the simulated truth.
Fits to the logarithm of the ratio between reconstructed and simulated energy indicate no significant overall bias and a resolution of $\sim0.024$ in the log ratio, which corresponds to $\sim6\%$.
The 68\% and 95\% empirical coverage intervals are 6\% and 18\% respectively.
These figures include the spread introduced by the energy calibration.
The reconstruction shows no significant energy-dependent bias, neither a bias in zenith angle.
Interestingly, the resolution is almost identical to the resolution found by Schl\"uter~et~al.~\cite{schlueter_2023_signal_model}, which hints at an intrinsic limit of the resolution for this method of measuring the electromagnetic energy not far beyond what is reported by Schl\"uter~et~al. and here. (See also~\ref{sec:discussion:energy_resolution}).

\begin{figure}
    \centering
    \includegraphics[width=\linewidth]{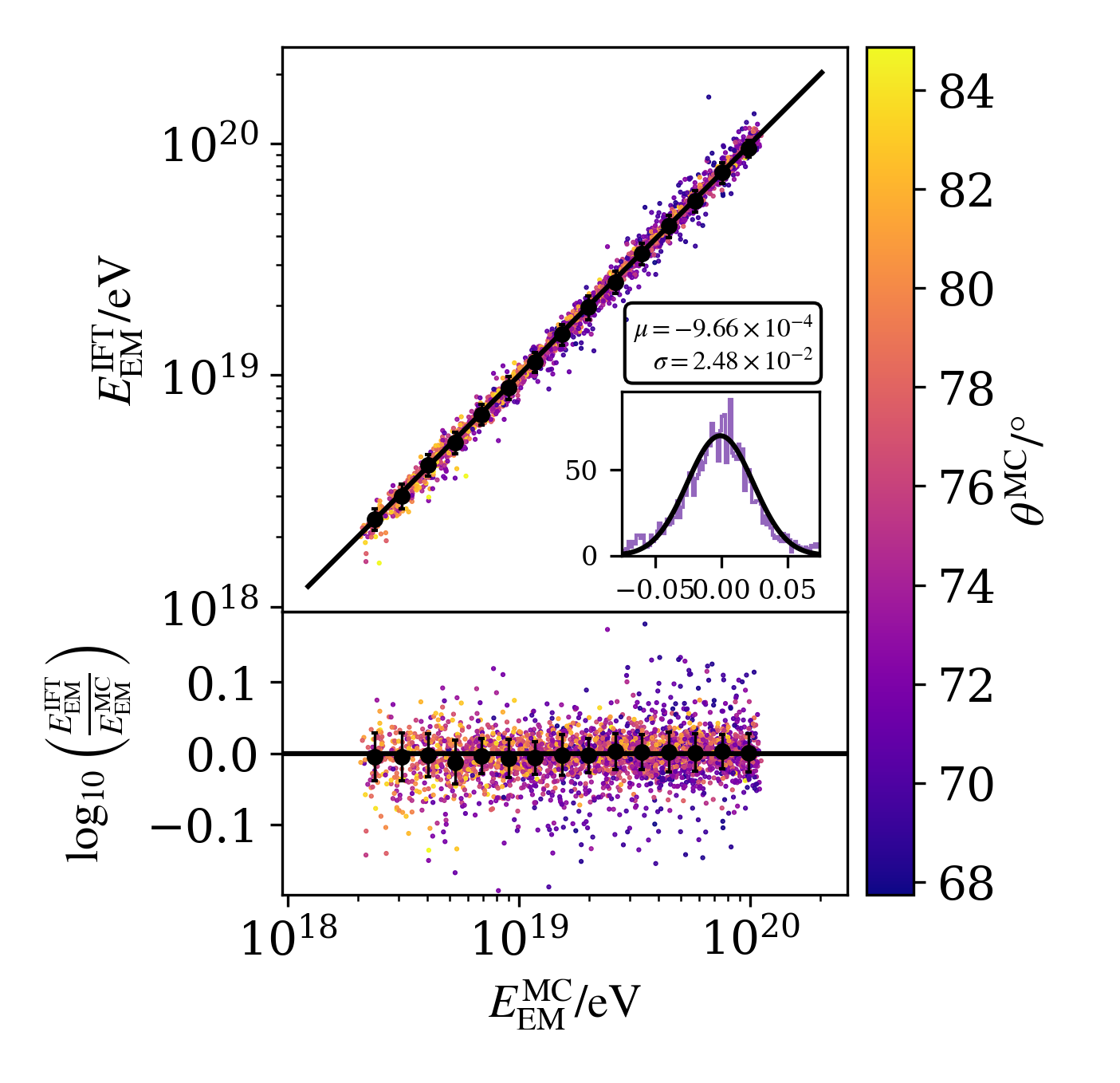}
    \caption{Comparison of the reconstructed electromagnetic energy. Similar to figure~\ref{fig:fluence}, except that the lower plot and inset show the logarithm of the ratio of true and reconstructed energy.
    In percentages, the mean of the Gaussian fit equates to -0.23\% and the standard deviation to 5.8\%.
    Colours indicate the simulated zenith angle. }
    \label{fig:Eem}
\end{figure}   

\subsection{Arrival direction}
\begin{figure}
    \centering
    \includegraphics[width=\linewidth]{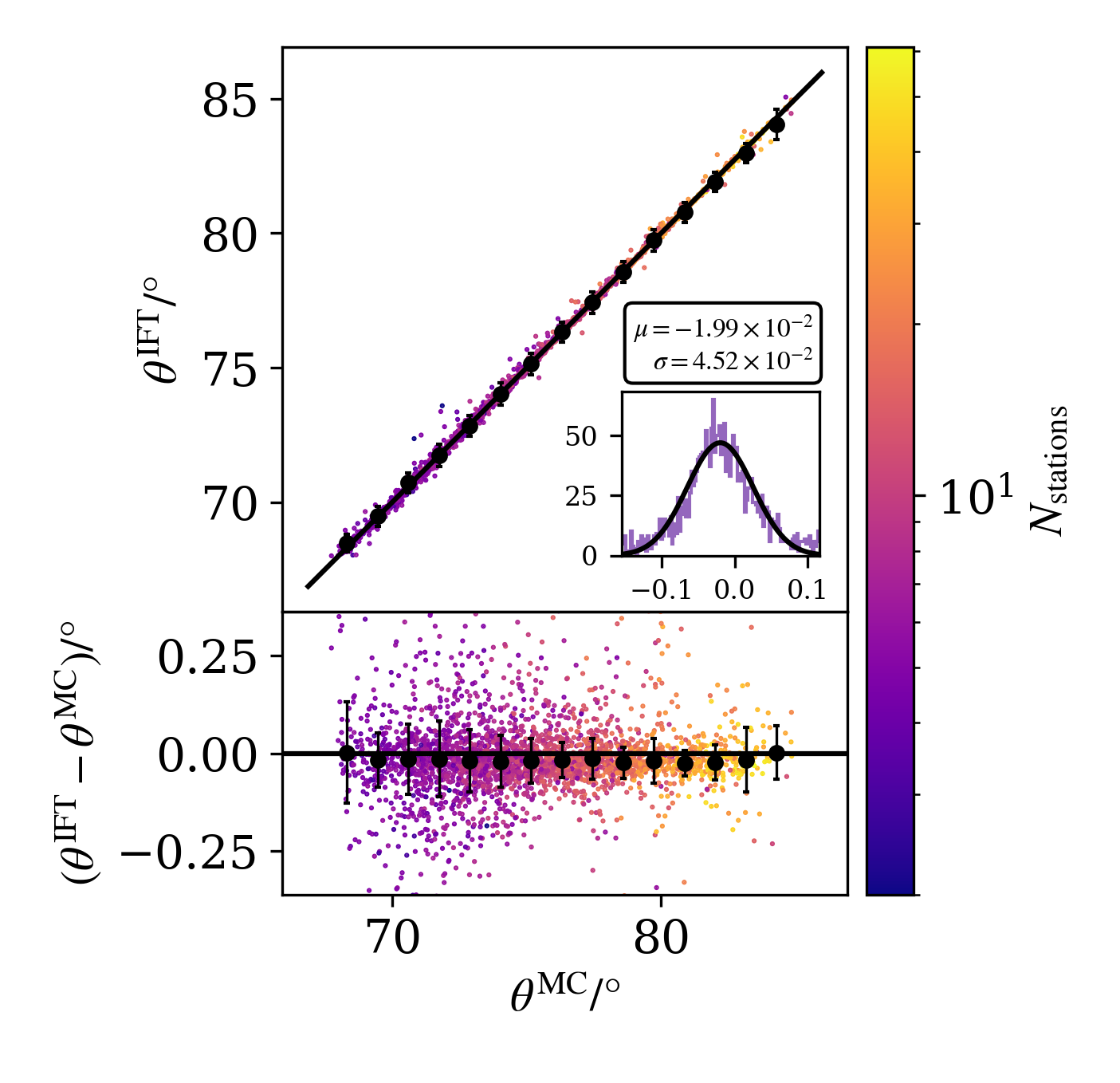}
    \caption{Comparison of the reconstructed zenith angle. Similar to figure~\ref{fig:fluence}, except that the lower plot and inset show the absolute deviation.
    Colours indicate the number of stations in that reconstruction.}
    \label{fig:theta}
\end{figure}
\begin{figure}
    \centering
    \includegraphics[width=\linewidth]{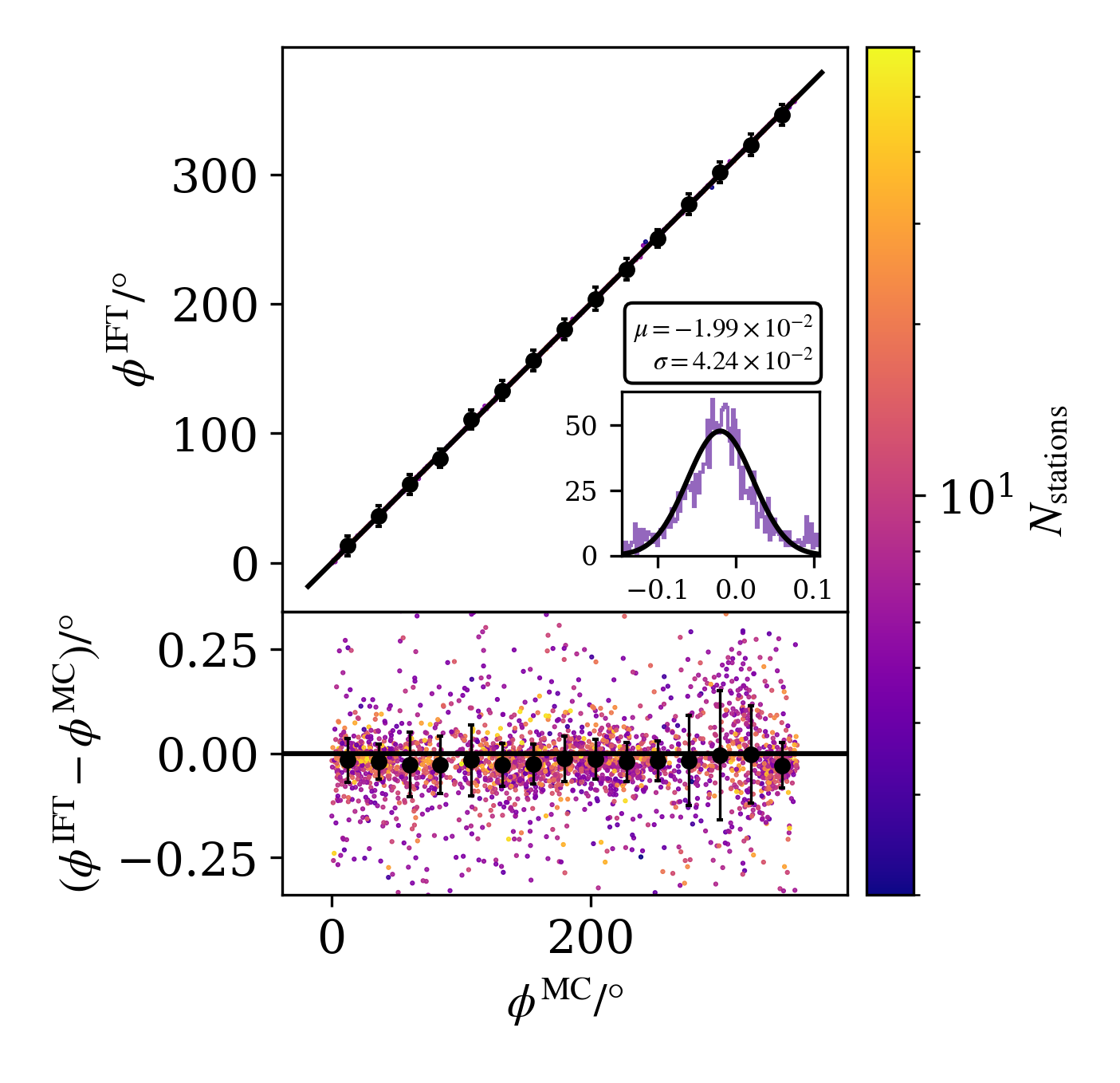}
    \caption{Comparison of the reconstructed azimuth angle, similar to figure~\ref{fig:theta}}
    \label{fig:phi}
\end{figure}
Comparison plots for the zenith and azimuth angle can be seen in figures~\ref{fig:theta} and~\ref{fig:phi}, respectively.
The performance is overall excellent and only minimally biased:
Both zenith and azimuth angle have a resolution of 0.05\degree and are slightly biased (with 0.02\degree) towards underestimation.
The bias-corrected empirical 68\% and 95\% coverage intervals are 0.06\degree and 0.26\degree for the zenith angle and 0.06\degree and 0.29\degree for the azimuth angle.
These indicate that the distributions depart from the normal distribution by a rather significant amount in their tails.
This is in agreement with the slight non-Gaussian shape of the distributions that can be seen in figures~\ref{fig:theta} and~\ref{fig:phi}.
The individual angular resolutions can be combined to the opening angle between the simulated and reconstructed arrival directions.
Based on the resolution in zenith and azimuth, the $1\sigma$ credible interval of the opening angle is 0.076\degree.
The empirical 68\% and 95\% coverage intervals are 0.08\degree and 0.33\degree

There does not appear to be an angle dependent bias, except for very inclined showers, where the zenith angle is slightly underestimated.
Simulations with more stations are reconstructed more precisely, as is indicated by the colour bar.
There are a few outliers which are all events with a low number of stations.
Since these resolutions are far below the typical resolutions of cosmic ray observatories (even for the radio detection method), it is not clear whether they are applicable to real world detectors. (For a more in-depth discussion see section~\ref{sec:discussion:ad}.)

\subsection{Shower maximum}
\begin{figure}
    \centering
    \begin{subfigure}[t]{0.49\textwidth}
        \includegraphics[width=\linewidth]{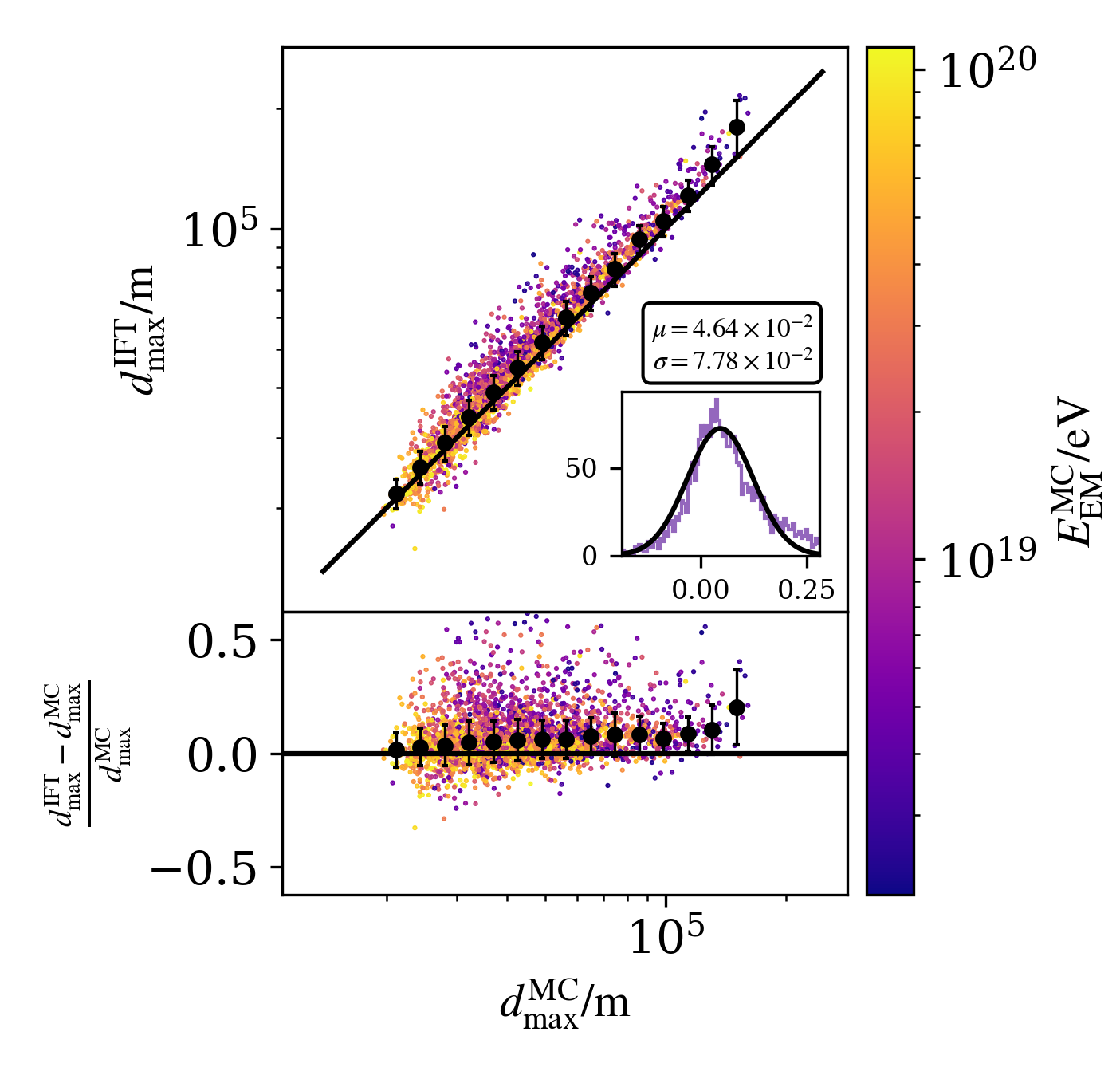}
    \end{subfigure}
    \caption{Comparison of the reconstructed distance to the shower maximum, similar to figure~\ref{fig:Eem}, except that the lower plot and inset show the relative deviation of the reconstructed $\dmax$.
    Colours indicate the simulated electromagnetic energy.}
    \label{fig:dmax}
\end{figure}
The performance of the reconstruction of the distance to the shower maximum can be seen in figure~\ref{fig:dmax}.
It is notable, that there is a tendency of overestimation of the distance to shower maximum.
Gaussian fits to the relative deviation indicate an overall bias of $\sim5$\% towards overestimation and a resolution of $\sim8$\%.
The 68\% and 95\% empirical coverage intervals are 8\% and 22\%, indicating that the distribution has elevated tails compared to a normal distribution.

Unfortunately, the resolution of the distance to the shower maximum does not translate to the depth of the shower maximum:
The depth of the shower maximum can be calculated from the geometrical distance, given the arrival direction and atmospheric profile.
For very inclined showers, as are discussed here, this is very sensitive to the performance of the angular reconstruction as well as the model of the atmosphere.
Even when using the exact same atmospheric model which was used to produce the simulations---a luxury, which an application of this method in the real world would not have---the resolution of the depth of the shower maximum is only $\sim 90\,\unit{\gram\, \centi\meter^{-2}}$.
This is expected for \ldf-based reconstructions on a sparse array.

\subsection{Uncertainty quantification}
\begin{figure*}
    \centering
    \begin{subfigure}[t]{0.4\textwidth}
        \includegraphics[width=\linewidth]{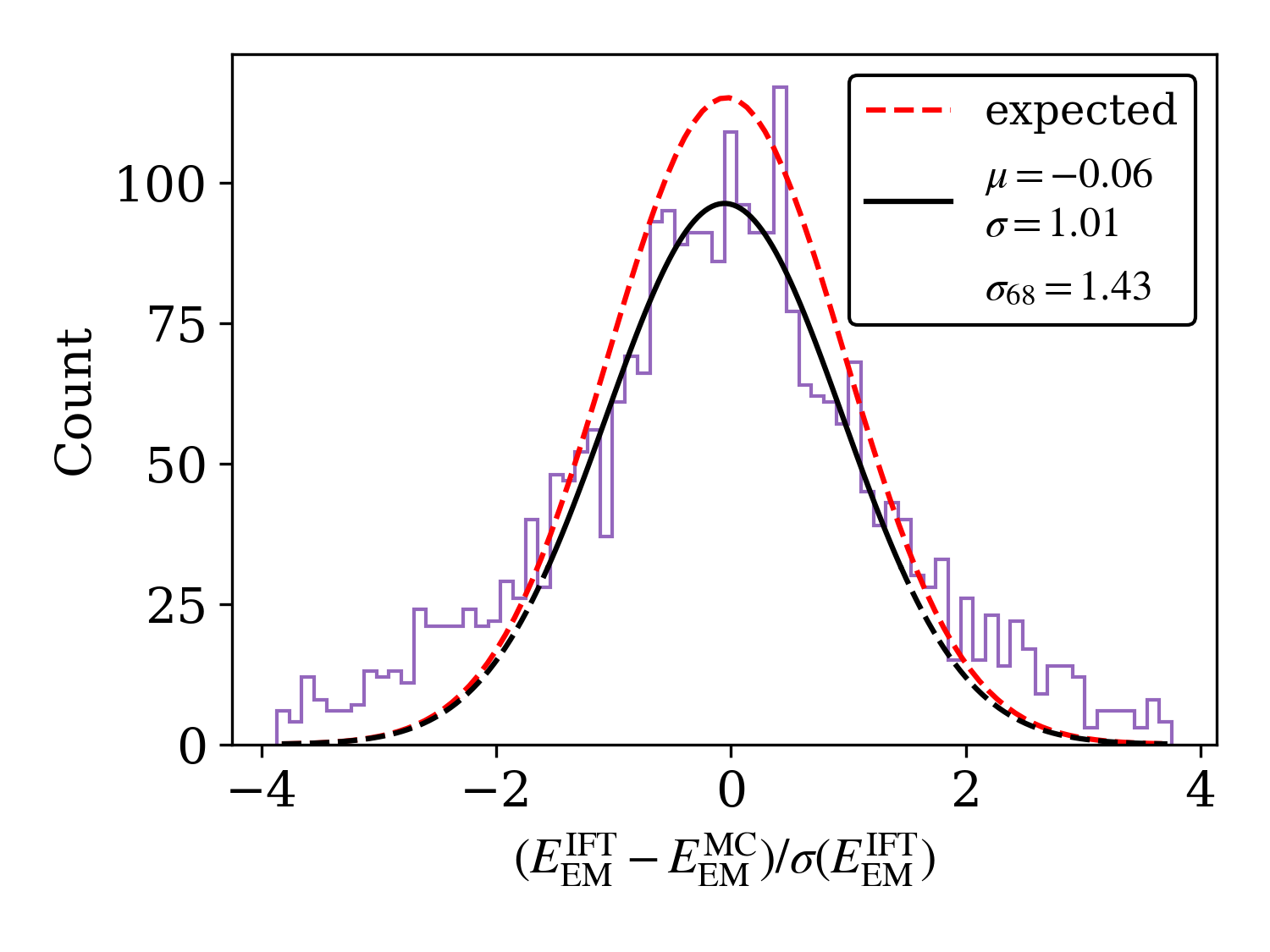}
        \caption{Electromagnetic energy}
    \end{subfigure}
    \begin{subfigure}[t]{0.4\textwidth}
        \includegraphics[width=\linewidth]{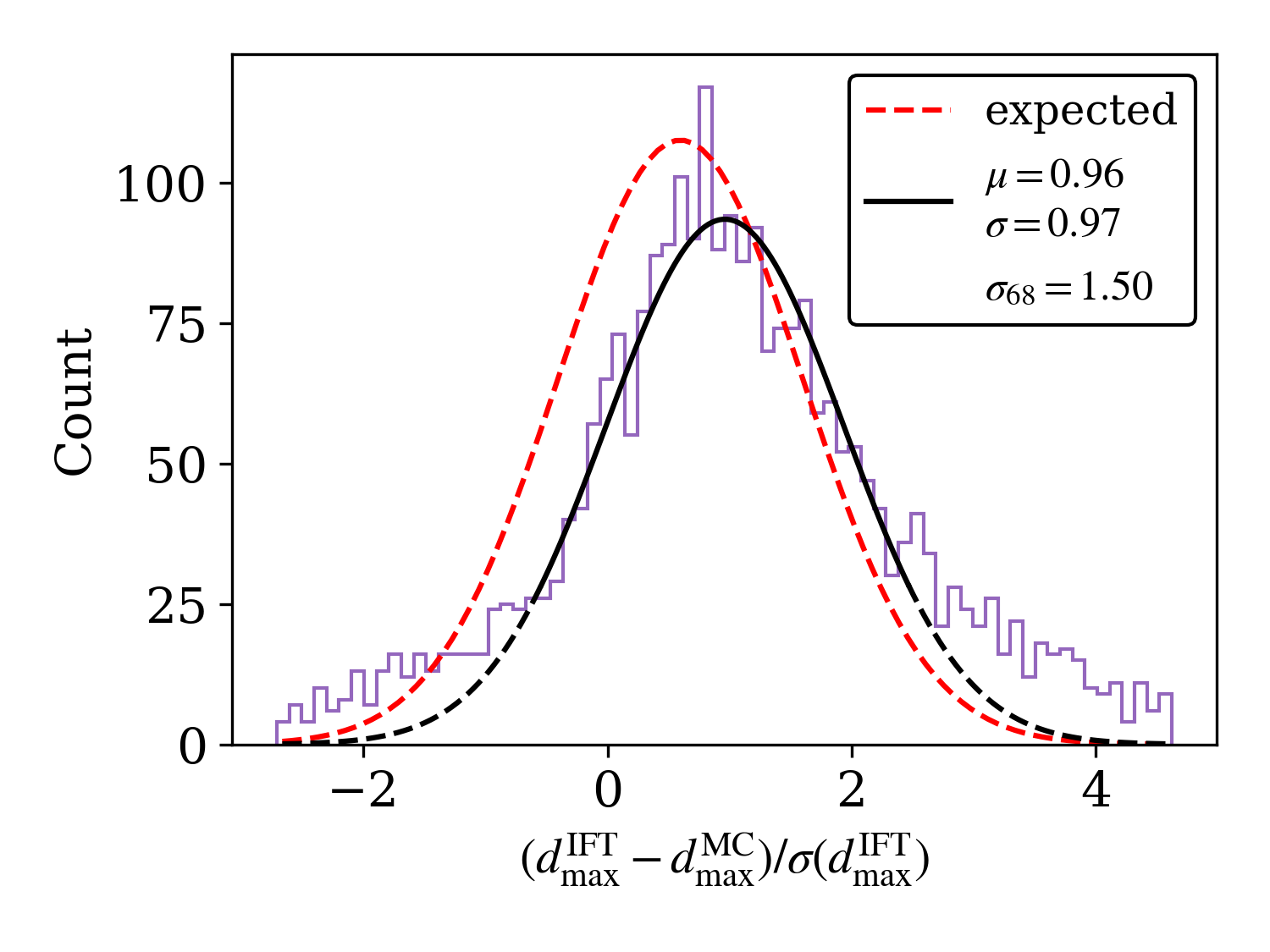}
        \caption{Distance to shower maximum}
    \end{subfigure}
    \begin{subfigure}[t]{0.4\textwidth}
        \includegraphics[width=\linewidth]{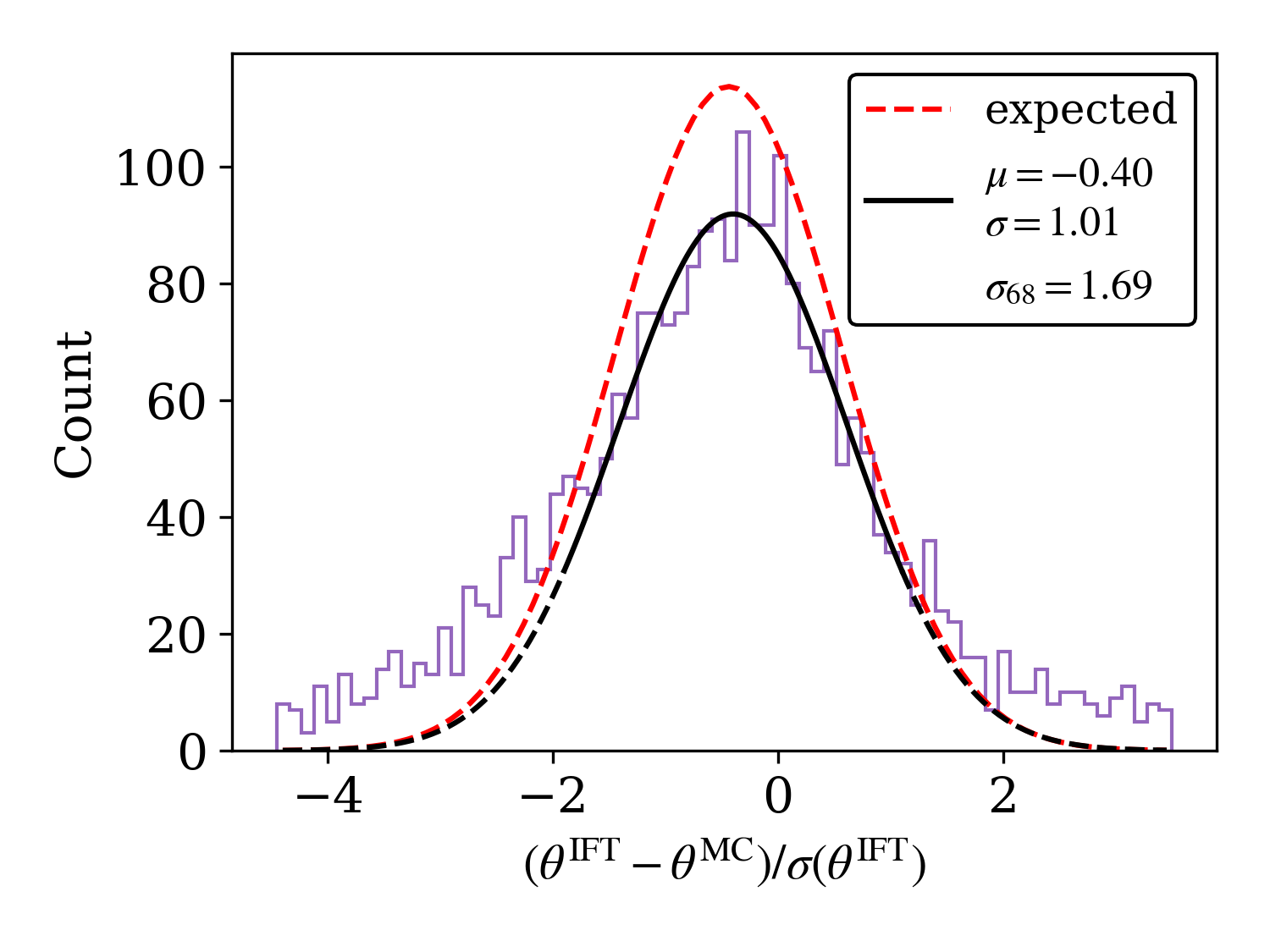}
        \caption{Zenith angle}
    \end{subfigure}
    \begin{subfigure}[t]{0.4\textwidth}
        \includegraphics[width=\linewidth]{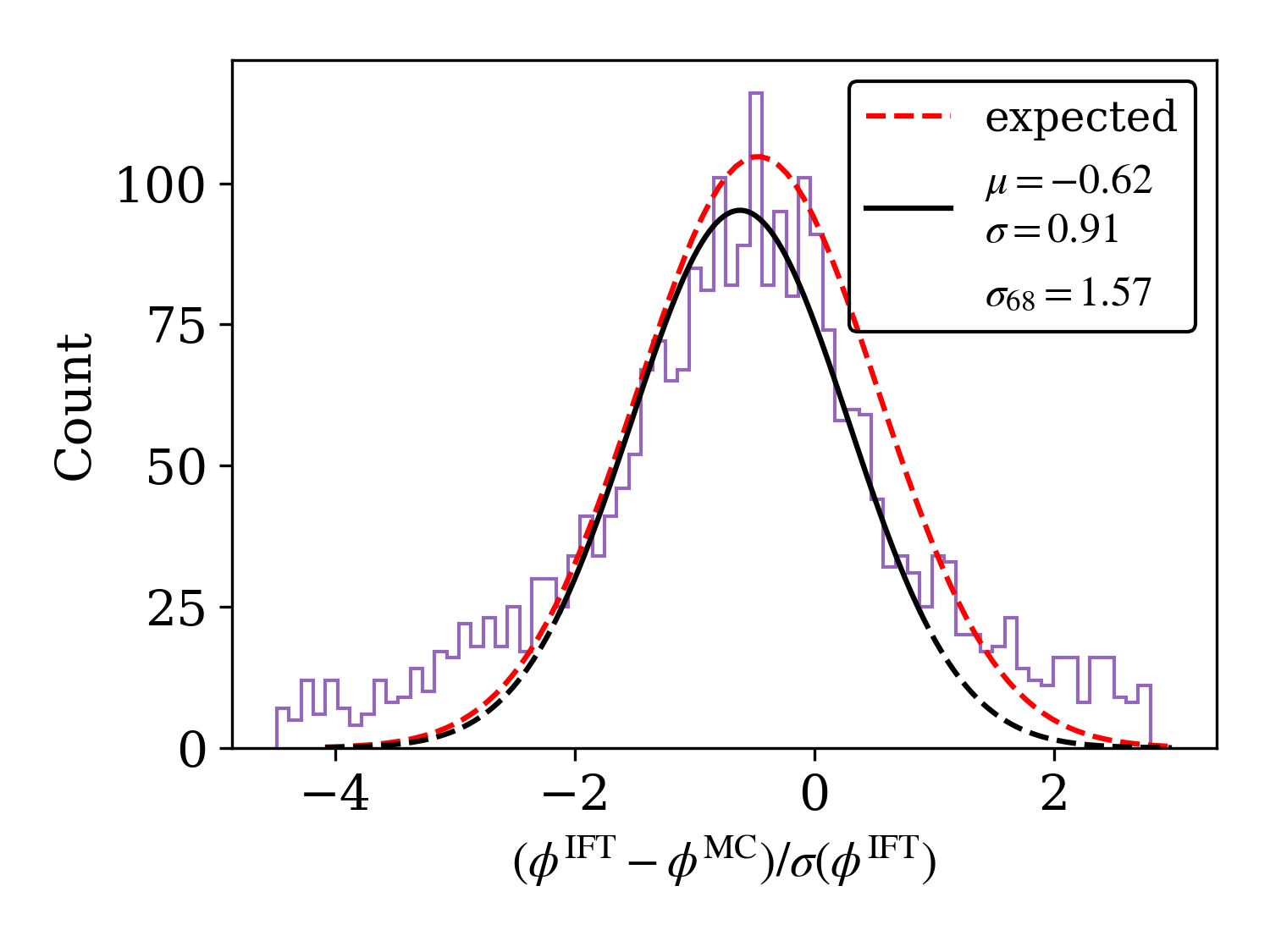}
        \caption{Azimuth angle}
    \end{subfigure}
    \begin{subfigure}[t]{0.4\textwidth}
        \includegraphics[width=\linewidth]{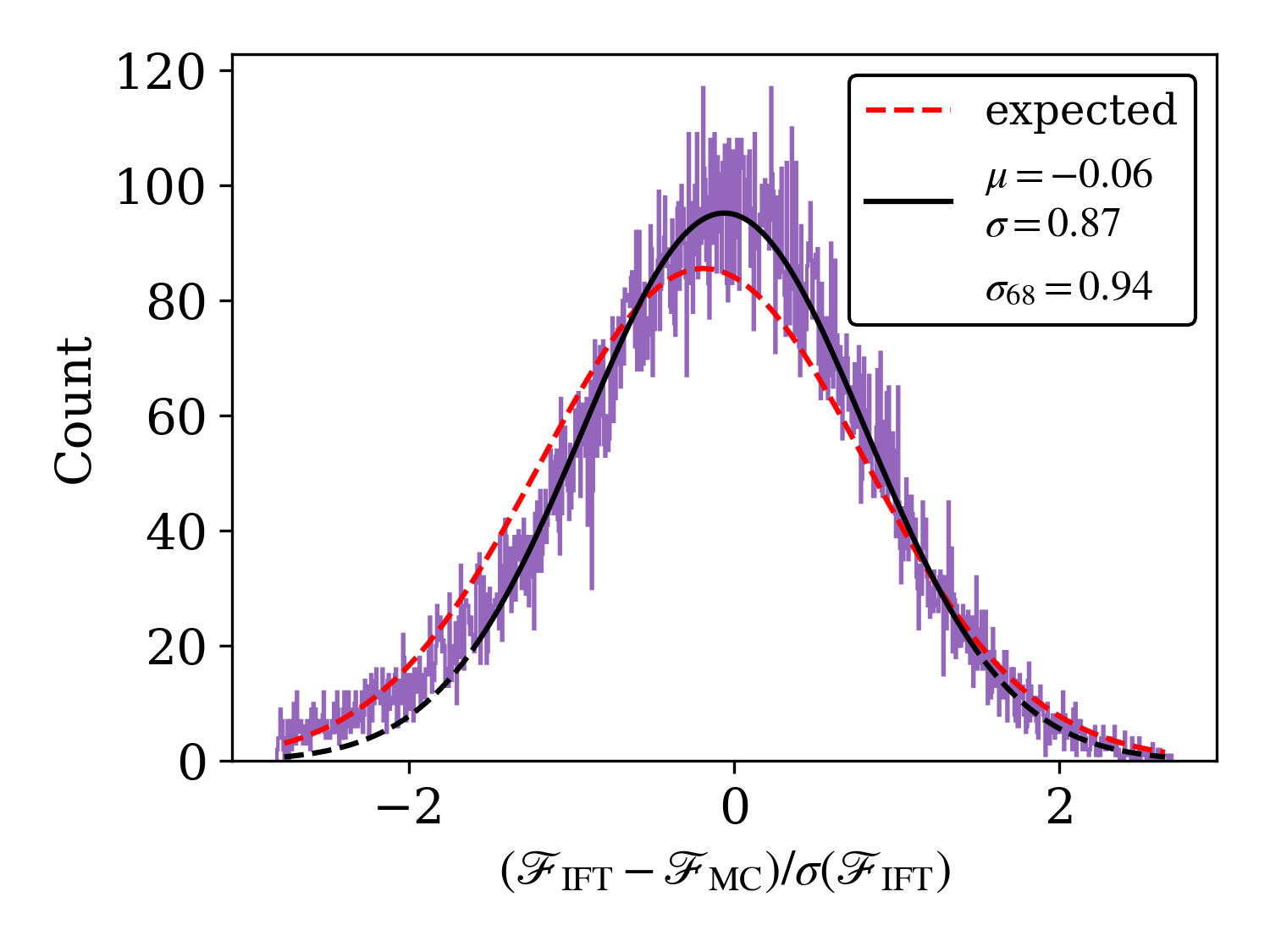}
        \caption{Energy fluence}
    \end{subfigure}
    \caption{Pull distributions for the reconstructed quantities with a Gaussian fit to the central peak (black line) and the expected distribution ($\sigma = 1$, red dashed line, shifted according to the reconstruction biases). Since the distributions are not exactly normal distributions, the 68\% width is provided as well.}
    \label{fig:pull_measured}
\end{figure*}
\begin{table}[]
    \centering
    \begin{tabular}{r|c|c}
        & $1\sigma$ (68\%) & $2\sigma$ (95\%) \\\hline
        $\Eem$    & $(50.2\pm1.4)\%$ & $(74.9\pm1.7)\%$ \\
        $\dmax$   & $(53.5\pm1.4)\%$ & $(79.0\pm1.7)\%$ \\
        $\theta$  & $(50.8\pm1.4)\%$ & $(74.7\pm1.7)\%$ \\
        $\varphi$ & $(47.0\pm1.3)\%$ & $(73.8\pm1.6)\%$ \\\hline
    \end{tabular}
    \caption{Coverage of the $1\sigma$ and $2\sigma$ credible interval from the posterior distribution for the main observables after correcting for reconstruction biases with finite sampling uncertainty.}
    \label{tab:credible_coverage}
\end{table}

The quality of the uncertainty quantification, which is a major reason to employ Bayesian inference methods, can be judged from the pull distributions of the reconstructed quantities.
If the uncertainties are well estimated, they should follow a standard normal distribution which is shifted according to the reconstruction biases found above.
Figure~~\ref{fig:pull_measured} shows these distributions for the reconstructions on simulations.

For the main observables it is noticeable, that these distributions do not follow the expectation (red dashed line) exactly.
A fit to just the central peak (black line) reveals, that the central peak by itself follows the expected normal distribution with unit width, the tails of the distribution however are elevated.
As a result, the 68\% width of the distributions are around 1.5.
The uncertainties for the depth of the shower maximum also appear to be skewed, but this is ultimately of no great concern, as the reconstruction quality is (expectedly) not sufficient for physics analyses, as described above.
Table~\ref{tab:credible_coverage} shows the coverage of the $1\sigma$ and $2\sigma$ credible intervals from the posterior distributions.
The coverage was calculated as the fraction of reconstructed showers for which the ground truth falls within 1 or 2 times the width of the approximate posterior distribution, respectively.
For this, the credible intervals were moved to correct for the reconstruction biases described above.
The coverage falls in-between the expectations from the Gaussian fit and the 68\% width of the pull distributions (for the latter, the expected $1\sigma$ coverage is about $\sim45\%$ and the expected $2\sigma$ coverage is about $\sim63\%$).
It should also be noted, that imposing stricter conditions on the quality of reconstruction can greatly reduce these elevated tails, but this comes at the cost of loosing about 20\% of the efficiency.

The uncertainty of the energy fluence on the other hand shows a much better uncertainty estimation, although here the width of the central peak indicates an overestimation by a factor $\sim 1.2$.
This is most likely a result of the stochastic processes, which not only introduce more freedom in the electric field, but as a consequence also more room for uncertainty.
The parameters of these processes were not optimised with regard to this, as the energy fluence is not a primary observable of this reconstruction method.

\section{Discussion}
The method described here and the quoted resolutions must be seen within the context of a simulation study.
Even though the simulation of radio measurements of cosmic rays is (comparatively) straight forward and precise, there are effects that it does not reproduce.
The instrument response as well as the model of the atmosphere assumed for this study are exactly the same for the simulation as for the reconstruction.
Antenna-to-antenna differences in amplification gain, originating from the tolerances of the components and their temperature dependences, are also not simulated and will have adverse effects.
Additionally, it is assumed that at the beginning of the \ift reconstruction, a prior reconstruction is performed which has a resolution of 10\% on the cosmic ray energy and 0.5\degree on the angular reconstruction, although it might be possible to relax this requirement.
The extent of these effects could only be estimated using measurements of cosmic rays.

\subsection{Forward model}\label{sec:discussion:model}
The forward model described in section~\ref{sec:model} already takes into account many sources of uncertainties and deviations, but still has some obvious points for improvement.
First and foremost, the adaptation of the \ldf model (section~\ref{sec:ldf}) can be performed in a more rigorous way.
Even though the method employed here (rather closely following the original) leads to acceptable results, it still does not address the secondary dependence of the parameters on the depth of the shower maximum (as discussed in~\cite{schlueter_2023_signal_model}).
Additionally the estimation of the deviation from the parameters is only done in the simplest way, by calculating the arithmetic mean and standard deviation of the distribution of the relative deviation. This implicitly assumes, that these are normally distributed.
It should also be noted, that the values for the position and shape of the Ornstein-Uhlenbeck process modelling deviations from the spectral shape and the inverse Gamma distribution ruling the modelling of \rfi have been set based on informed guesses, rather than rigorous performance testing.
These could possible be improved by a dedicated study into their influence on the reconstruction performance.

\subsection{Variational Inference}\label{sec:discussion:likelihood}
For the variational algorithm used here, the likelihood function was somewhat simplified.
First and foremost, the likelihood was assumed to follow a continuous normal distribution for the time series.
In a real detector, this is not the case due to aliasing effects from the \adc.
We have explicitly introduced these effects in the detector simulation and accounted for them in the reconstruction by setting a relatively high \snr threshold, thus the findings of the performance study remain accurate to the real world situation.
Additionally, no off-diagonal (correlation) terms are considered in the covariance of the Gaussian likelihood, although they are undoubtedly present.
For the waveform, the antenna response pattern and band pass filter impart a distinctive impulse response on the measured signal introducing correlations between neighbouring voltage samples.
For the arrival times, anchoring the arrival time to the measured pulse time of an antenna also introduces correlations.

The challenge arises in finding an implementation of a Gaussian likelihood that is usable with the MGVI algorithm and can deal with these off-diagonal terms in the covariance matrix.
The reference implementation of a Gaussian likelihood in the NIFTy package requires the application of the the precision matrix (being the inverse of the covariance matrix).
Unfortunately, it is not feasible to hold the full matrix (over all antennas, channels and voltage samples) in working memory, requiring some sort of parametrisation.
At the time of development, the authors were not aware of a suitable parametrisation, however the frequency domain formulation explored by Ravn~et~al.~\cite{ravn_likelihood} seems promising for future improvements of this method.
While the correlations in the waveform are relatively small and local, the correlations in the arrival time could introduce a significant bias based on the selection of the reference antenna.
For that reason, a small subset of simulations was reconstructed with varying reference antennas.
No significant changes in the approximate posterior distributions of the zenith and azimuth angle could be found, indicating that the simplification is permissible.

To judge whether the setup of forward model, likelihood and variational inference is capable of converging in a reasonable way, it was tested using synthetic data, generated by the forward model itself.
In such a self-consistency check, the inevitable inaccuracies from approximations in the modelling process do not play any role.
These checks were unremarkable and showed good performance.
A more quantitative analysis, to more thoroughly divide between modelling approximations and the capabilities of the sampling algorithm may be done using, for example, the ``simulation-based calibration'' approach described by Talts~et~al.~\cite{talts}, to help develop future improvements of this reconstruction method.

The influence of the iteration limit, number of samples and initial position on the inference have been evaluated as well using a small subset of simulations.
For the iteration limit no significant change in the posterior distributions was found.
Increasing the number of samples showed a small change in the approximate posterior distributions and a small improvement in the resolution, while also aggravating the out-of-memory problem described above.
Since the precision of the method described here is satisfactory, it seems unnecessary to increase the number of posterior samples.
It was also found that the reconstruction seems to be somewhat sensitive to the initial position, with individual examples changing as much as half the reported resolution in the electromagnetic energy, although the average difference remains negligible.
This seems to indicate that the measurement of some air showers can generate many local minima in the posterior distribution, although the large performance study shows that this only effects some edge cases.

\subsection{Energy resolution}\label{sec:discussion:energy_resolution}
The energy resolution obtained here (6\%) is conspicuously similar to the energy resolution obtained from a simple least-squares fit to the \ldf model~\cite{schlueter_2023_signal_model}.
A possible explanation is that this is nearing the limit of the resolution set by shower-to-shower fluctuations, which cannot be accounted for in a parametrisation.
The electromagnetic energy can be calculated from the radiation energy (that is the integrated energy fluence in the shower plane), as described by Glaser et al.~\cite{glaser2016simulation}.
However, since this calculation contains a parametrisation of a probabilistic process, it will only give the average electromagnetic energy for a shower with the given radiation energy.
The authors show that this is accurate within 2.7\%.
The translation to electromagnetic energy also requires the application of correction factors based on the arrival direction and the density at shower maximum. This introduces additional uncertainties stemming from the reconstruction of the arrival direction and the distance to the shower maximum as well as the atmospheric model.
Additionally, it has been shown, that air showers with the same longitudinal development differ in the radio signal by up to $\sim4\%$ in amplitude~\cite{DESMET2024102923}.
This therefore hints at an intrinsic resolution of air shower measurements at the level of a few percent.

\subsection{Angular resolution}\label{sec:discussion:ad}
The angular resolution found in this simulation study (0.05\degree in zenith and azimuth angle each) is remarkable, seeing that cosmic ray detectors are usually cited with a resolution of $\sim0.5$\degree~\cite{auger_sd_reconstruction_paper}.
Radio detectors, which have generally better resolutions than particle detectors, are quoted with a resolution of at best 0.1\degree~\cite{schlueter_2021_icrc}.

A minimum feasible value for the angular resolution can be estimated with the resolution approximation $\delta = \lambda/D$ common in radio astronomy.
When applied to the simulated detector configuration ($f_{\max} = 80\,\unit{MHz}$, antenna spacing $1.5\,\unit{km}$), it gives an expected resolution limit of 0.03\degree for an event with 5 stations in a row (longest ``baseline'' 7.5\,\unit{km}), and 0.008\degree for 20 stations.
According to this estimate, the results obtained here are plausible.

The detector simulation used here is very realistic and includes, with the exception of the antenna-to-antenna variations in the instrument response, all known sources of uncertainty:
Clock jitter is taken into account by adding a random offset drawn from a normal distribution with a width of $1\unit{\nano\second}$ to the simulated arrival time, corresponding to the accuracy achievable using phase information from known transmitters (''beacon calibration``)~\cite{beacon_calibration}.
The group delay and dispersion from the antenna and analogue chain are simulated by folding in a full, realistic, instrument response.
Additionally, the binning introduced by a sampling rate of $250\unit{\mega\hertz}$ is simulated, even though this should have little effect.

To asses the improvement achieved with the method described here, a least squares fit to the wavefront model was performed using the exact same detector simulation as in the performance study. This resulted in a resolution of $0.08^\circ$ in the zenith and azimuth angle, although the uncertainties were underestimated by a factor $\sim 1.5$, based on their pull distributions.
The 68\% and 95\% empirical coverage intervals are 0.10\degree and 0.22\degree for the zenith angle and 0.09\degree and 0.25\degree for the azimuth angle respectively.
This behaviour is similar with regards to the elevated tails of the distributions which were also present in the method described here.
This indicates that with this new method, the distribution of reconstructed zenith and azimuth angles can be narrowed, while retaining a similar behaviour for some outliers.
It also means that the method presented here increases the resolution by $0.03^\circ$ over traditional reconstruction methods for radio detectors and a factor 10 compared to those for particle detectors.

A possible explanation for this improved resolution can be found in several improvements to the inference of the arrival direction:
Contrary to most methods, the effective refractive index is calculated explicitly, instead of leaving it as a fitted correction factor to the speed of light.
Additionally, the radius of the assumed spherical wave front is correlated to the distance to the shower maximum used in the inference of the \ldf, thereby adding information that is not available to a fit of the arrival times alone.

Ultimately, the only way to check the validity of these resolutions is to apply this method to measured air showers and compare the results with more traditional methods.

\section{Conclusion}
We have presented here a novel method for the reconstruction of inclined air showers from radio measurements, using Bayesian Inference and semi-parametric modelling to obtain parameter estimates.
It is based on a fully differentiable forward model, based on the current understanding of air shower radio emission, linking primary shower observables to the measured voltage traces and arrival times in the detector.
For the first time, this incorporates the reconstruction of the radiated electric field, the energy and the arrival direction of inclined air showers.

The method has been tested with an extensive library of CoREAS simulations of inclined air showers. To obtain a most realistic performance, the simulated electric fields have been folded through the detector response and measured noise has been added. 
Reconstructing these simulations and comparing the results to the simulated ground truth, the energy resolution of this reconstruction method has been shown to be 6\% and the angular resolution 0.05\degree in zenith and azimuth angle ($\approx0.076$\degree in the opening angle), where the reconstruction is successful.
The resolution of the shower maximum is only $~90\,\unit{\gram\,\centi\meter^{-2}}$, as is expected for \ldf-based methods for a sparse array.
Pending further confirmation of the excellent angular resolution, this reconstruction method promises a major advancement in the reconstruction of inclined air showers.

\section*{Acknowledgements}
Simon Str\"ahnz, Karen Terveer and Vincent Eberle acknowledge funding from the Federal Ministry of Research, Technology and Space of Germany for the project ErUM-IFT: Informationsfeldtheorie für Experimente an Großforschungsanlagen. (Förderkennzeichen: KIT 05D23VK3, FAU 05D23WE2, MPA 05D23EO1).
We specifically thank our colleagues from the ErUM-IFT consortium for their fruitful comments and suggestions during our consortium meetings.

The authors gratefully acknowledge the computing time provided on the high-performance computer HoreKa by the National High-Performance Computing Center at KIT (NHR@KIT). This center is jointly supported by the Federal Ministry of Research, Technology and Space and the Ministry of Science, Research and the Arts of Baden-Würt\-tem\-berg, as part of the National High-Performance Computing (NHR) joint funding program. HoreKa is partly funded by the German Research Foundation (DFG).

We thank the radio group of the Pierre Auger Collaboration for the comments and discussions during the development of this reconstruction methods. We thank the Pierre Auger Collaboration for providing the simulation library and the \Offline software framework, which was used for accurate detector simulation; as well as for the noise measurements which were needed to perform a realistic simulation study.

\bibliographystyle{elsarticle-num}
\footnotesize
\bibliography{bibliography}

\end{document}